\documentclass[acmsmall,screen,nonacm]{acmart}
\acmConference[PLDI '27]{ACM SIGPLAN Conference on Programming Language Design and Implementation}{June 2027}{Atlanta, GA, USA}
\acmYear{2027}
\acmDOI{}
\acmISBN{}
\setcopyright{none}

\usepackage{booktabs}
\usepackage{array}
\usepackage{amsmath}
\usepackage{xcolor}
\usepackage{colortbl}
\usepackage{listings}
\usepackage{multirow}
\usepackage{url}
\usepackage{xspace}
\usepackage{tikz}
\usetikzlibrary{positioning,arrows.meta,fit,calc,shapes.misc,backgrounds,decorations.pathreplacing}
\usepackage{pgfplots}
\pgfplotsset{compat=1.17}
\usetikzlibrary{patterns}
\pgfplotsset{every axis/.append style={font=\footnotesize,tick label style={font=\footnotesize},label style={font=\footnotesize},legend style={font=\footnotesize}}}
\usepackage{mathpartir}
\usepackage{tcolorbox}
\usepackage{balance}
\usepackage{algorithm}
\usepackage{algpseudocode}
\definecolor{oiOrange}{HTML}{E69F00}
\definecolor{oiSky}{HTML}{56B4E9}
\definecolor{oiGreen}{HTML}{009E73}
\definecolor{oiYellow}{HTML}{F0E442}
\definecolor{oiBlue}{HTML}{0072B2}
\definecolor{oiVerm}{HTML}{D55E00}
\definecolor{oiPurple}{HTML}{CC79A7}
\colorlet{ok}{oiGreen}        %
\colorlet{bad}{oiVerm}        %
\colorlet{opn}{black!55}      %
\colorlet{cOurs}{oiBlue}      %
\colorlet{cModel}{oiOrange}   %
\colorlet{kfact}{oiSky!25}    %
\colorlet{kname}{oiYellow!35} %
\colorlet{kintro}{oiPurple!22}%
\colorlet{kframe}{black!7}    %
\colorlet{kassert}{white}     %
\colorlet{kverif}{oiBlue!15}  %
\colorlet{kmodel}{oiOrange!25}%

\usepackage{wrapfig}
\newcommand{\oursys}{\textsc{Tracepiler}\xspace}   %
\newcommand{\ourlang}{\textsc{Ore}\xspace}         %
\newcommand{\ourlib}{\textsc{WordLib}\xspace}     %
\newcommand{\tl}{\ourlang}

\definecolor{tpControl}{HTML}{6A3D9A}
\definecolor{tpDeclaration}{HTML}{864B16}
\definecolor{tpContract}{HTML}{9B3B55}
\definecolor{tpClaim}{HTML}{0072B2}
\definecolor{tpObject}{HTML}{24445C}
\definecolor{tpProperty}{HTML}{007B68}
\definecolor{tpNumber}{HTML}{9A5700}
\definecolor{tpType}{HTML}{626600}
\definecolor{tpState}{HTML}{A04478}
\lstdefinelanguage{TraceSurface}{
 sensitive=true,
 morekeywords=[1]{claim,qed,for,fix,suppose,assume,split,case,end,obtain,consider,check,replay,STEP,have,by,exact,intro,apply,theorem,namespace,part},
 morekeywords=[2]{says,since,because,answer,method,implicit,vague,computed,at,with,in},
 morekeywords=[3]{One,Some,Part,Sum,Rest,Member,Fraction,Shared,Either,Between,Takes,Fresh,Converts,Nat,Int,Rat,Real,Set,Finset},
 morekeywords=[4]{per,ratio,average,shift,scale,round_up,round_down,abs,mod,Quantity,count,dollars,minutes,hours,days,weeks,years,pounds,rate,gcd,lcm,Prime,ModEq,degree,coeff,derivative},
 morekeywords=[5]{now,after,away},
 morekeywords=[6]{lang,fact,ask,let,new,event,class,def,world,know,convert,kind,notation,where,assumption,import,var,remark,missing},
 morekeywords=[7]{additive,position,product,shifts,lowers,scales,makes,pass},
 morecomment=[l]{\#},morestring=[b]"
}
\tikzset{tpbox/.style={draw=black!45,rounded corners=2pt,fill=white,align=center,font=\small,inner sep=6pt},
 tpcore/.style={tpbox,draw=oiBlue,fill=oiBlue!7},
 tpfact/.style={tpbox,fill=oiSky!12},
 tpchecked/.style={tpbox,draw=oiGreen,fill=oiGreen!7},
 tpproposed/.style={tpbox,dashed,draw=black!55,fill=black!3},
 tparrow/.style={-{Latex[length=2mm]},thick,draw=black!65},
 tplabel/.style={font=\footnotesize,align=center,fill=white,inner sep=2pt}}

\lstdefinelanguage{Ore}{
 sensitive=true,
 morekeywords=[1]{for,suppose,assume,cases,case,split,end,obtain,let,contradiction,induction,wlog,suffices},
 morekeywords=[2]{since,so,answer,only,with,where},
 morekeywords=[6]{import,given,fact,def,ask,prove,event,kind,law,theorem,assumption,attr,extends,library,problem,solution,step,opaque,remark,likely},
 morecomment=[l]{\#},morestring=[b]"
}
\lstdefinestyle{ore}{language=Ore,
 keywordstyle=[1]\color{tpControl}\bfseries, keywordstyle=[2]\color{tpClaim}\bfseries, keywordstyle=[6]\color{tpDeclaration}\bfseries,
 commentstyle=\color{black!55}\itshape, stringstyle=\color{black!55}\itshape,
 literate={ℕ}{{$\mathbb{N}$}}1 {ℤ}{{$\mathbb{Z}$}}1 {ℚ}{{$\mathbb{Q}$}}1 {∣}{{$\mid$}}1 {∑}{{$\sum$}}1 {∈}{{$\in$}}1 {≤}{{$\le$}}1 {∀}{{$\forall$}}1 {∃}{{$\exists$}}1 {→}{{$\to$}}1 {¬}{{$\neg$}}1 {∧}{{$\wedge$}}1 {≠}{{$\ne$}}1 {—}{{---}}1}
\newcommand{\ore}[1]{\lstinline[style=ore,basicstyle=\ttfamily\small]|#1|}  %
\newcommand{\vF}{\textcolor{oiGreen!80!black}{\textsf{proved}}\xspace}
\newcommand{\vR}{\textcolor{oiVerm}{\textsf{refuted}}\xspace}
\newcommand{\vO}{\textcolor{oiOrange!85!black}{\textsf{open}}\xspace}
\newcommand{\vW}{\textcolor{oiVerm}{\textsf{withdrawn}}\xspace}
\newcommand{\vJ}{\textcolor{oiOrange!85!black}{\textsf{jump}}\xspace}
\newcommand{\vC}{\textcolor{oiBlue}{checked proof}\xspace}
\newcommand{\vCs}{\textcolor{oiBlue}{checked proof of each}\xspace}
\newcommand{\kw}[1]{\text{\ttfamily\bfseries #1}}
\providecommand{\cat}{\mathbin{+\!\!+}}

\begin{document}
\sloppy

\title[Tracepiler]{Tracepiler: Reasoning Traces as Programs: A Language and Checked Verdicts for Natural-Language Reasoning}

\author{Yeqi Gao}
\affiliation{\institution{University of Toronto}\city{Toronto}\country{Canada}}
\email{yeqi@cs.toronto.edu}
\author{Xujie Si}
\affiliation{\institution{University of Toronto}\city{Toronto}\country{Canada}}
\email{six@cs.toronto.edu}

\begin{abstract}
Language models now write out their reasoning, and people act on it. Yet a right answer can rest on a step that is false, or on one that is true and does not follow from the reason it gives. Checking the answer sees neither, and a prover that finds its own proof of the final claim says nothing about the inference the text made. We treat a reasoning trace as a program: its steps are actions on a \emph{reasoning world}, and checking the trace is giving that program a semantics. \ourlang is a small language in which a model rewrites a trace step by step. Every action, right or wrong, has a defined effect on the world and owes two obligations: that its claim follows from the world, and that it follows from the reason the step states. A claim refuted by a checked countermodel is withdrawn, which makes the first error of a trace well defined and keeps the world consistent. A domain is a library written in \ourlang, with definitions, checked theorems, and named assumptions that verdicts carry. Evidence is found by untrusted search and accepted only by small checkers and a kernel. On word problems, \oursys certifies every correct trace and is more accurate than the strongest of seven models used as judges, and Lean independently re-proves every verdict; a substantial share of the correct traces contain a true step that its stated reason does not support. On olympiad number theory \oursys locates more first errors than any judge, and a small language model used as an untrusted prover, each proof checked by Lean, proves most of the obligations its own search leaves open.
\end{abstract}

\maketitle

\section{Introduction}
\label{sec:intro}

Language models now reason in writing. Asked a question, they produce a chain of steps before an answer~\cite{cot}, and models trained to reason at length~\cite{deepseekr1} solve problems of the International Mathematical Olympiad~\cite{alphaproof,geminiimo} and draft research papers~\cite{lu2024aiscientist}. People, and the systems built on these models, read the reasoning as well as the answer and act on both. Producing such text has become nearly free. Checking it has not, and the gap matters because fluent reasoning is not sound reasoning: proofs written by the strongest models for olympiad problems read well and are often wrong~\cite{petrov2025proof}, and the reasons a model states need not be the reasons for its answer~\cite{turpin,lanham}. A right answer can rest on a step that is false, or on a step that is true and does not follow from the reason it gives. Checking the answer sees neither, and neither does solving the problem again.

What is checked today falls short of the reasoning in two ways. The first approach asks a second model. Judges and process reward models~\cite{zheng2023judge,prm800k} return an opinion with no evidence that could be inspected, and on benchmarks built to test them they miss a large share of first errors, more as the mathematics gets harder~\cite{mrgsm8k,processbench,hard2verify}. The second approach is formal. Autoformalization and neural theorem proving~\cite{autoformalization,draftsketchprove,alphaproof} yield proofs that a kernel checks, but they are proofs of \emph{statements}: a prover that finds its own proof of the final claim has verified the claim and said nothing about the inference the text made. Recent systems formalize a trace step by step~\cite{dtv,safe,vericot}, each step a statement checked against premises that a pipeline selects. What none of them supplies is an account of what the trace as a whole \emph{means}: which premises a step may use and why, what a scope or a supposition contributes, and above all what becomes of the reasoning after a step that is wrong.

These are questions programming languages has answered for programs, with a syntax, a semantics, and obligations whose discharge is checked~\cite{hoare,pcc,compcert}. This paper gives the same treatment to reasoning. \emph{A reasoning trace is a program whose steps are actions on a reasoning world, and checking the trace is giving that program a semantics.} The reasoning world holds what the problem states and what the trace has established so far; whether a step is good is a relation between its claim and that world, and the semantics makes the relation precise. We present \ourlang, a small language in which a model rewrites a trace step by step, and \oursys, which elaborates an \ourlang program into proof obligations and decides them with evidence that is checked. Four principles shape the language, and each is visible in what the system reports.
\begin{itemize}
\item \emph{The program records the trace and does not judge it.} A wrong claim is written as the claim it is, so the language needs a semantics for programs that are wrong: every action has a defined effect on the reasoning world and a defined obligation, whether its claim is true or not.
\item \emph{Truth and support are separate obligations.} A step owes that its claim follows from everything visible in the reasoning world and, separately, that it follows from the reason the step itself states. A claim can be true and unsupported; we call such a step a \emph{jump}. Answer checking and re-solving cannot see a jump, and a quarter of our correct word-problem traces contain one.
\item \emph{A refuted claim is withdrawn.} When a checked countermodel shows that a claim does not follow from the world it acts on, the claim does not join the world, and later steps are judged against what actually holds. This makes the first error of a trace well defined and keeps the world consistent.
\item \emph{A domain is a library, and its assumptions have names.} What a domain knows is a library written in \ourlang itself: definitions, theorems proved by \ourlang bodies, and assumptions. A word problem never says that a quantity nobody touches stays the same; the library says so, as a named assumption, and a verdict that rests on it carries its name. Word problems import \ourlib and mathematical arguments Mathlib~\cite{mathlib}; nothing else differs.
\end{itemize}

Evidence is found by untrusted search and accepted only when checked: a proof counts when a small checker accepts its certificate or a kernel for the logic of Lean~4~\cite{lean4} accepts its term, and a countermodel when it is evaluated and found to satisfy every premise and falsify the claim. The same boundary lets a language model serve as a prover without being trusted.

\paragraph{Results.} We evaluate on 300 traces of GSM8K word problems~\cite{gsm8k,mrgsm8k} and on the 41 number-theory traces of Hard2Verify~\cite{hard2verify}, with programs written by Haiku~5.5 and Sonnet~5.5. On the word problems every one of the 135 correct traces receives a certificate: each of its obligations is proved, and all 43{,}379 proofs and 1{,}088 refutations of the run are re-proved independently by Lean. \oursys locates the first wrong step of 154 of the 165 wrong traces with a checked countermodel and raises no alarm on a correct trace (289 of 300 traces exact); the strongest of seven models used as direct judges reaches 283. Removing the library leaves 13 certificates and removing the named assumptions leaves 101, so the certificates rest on the library as the design says they should. On the olympiad traces \oursys locates more first errors than any judge (36 of 41 traces exact, against 31), again by countermodels. Its built-in search proves only half of the obligations of the correct proofs; with a small model writing one Lean proof per open obligation, each accepted only when Lean checks it, 96\% are proved and the first olympiad traces are certified (\S\ref{sec:eval}).

\paragraph{Contributions.}
\begin{itemize}
\item \textbf{A language of reasoning actions and its semantics} (\S\ref{sec:calculus}, \S\ref{sec:metatheory}): a core of seven actions on a reasoning world, each with a definite effect and definite obligations, a soundness theorem for certificates, and the condition under which withdrawal keeps the world consistent.
\item \textbf{Domain knowledge as libraries of the same language} (\S\ref{sec:libraries}): kinds, definitions, theorems with checked bodies, laws, and named assumptions that verdicts carry.
\item \textbf{Checked evidence with a small trusted base} (\S\ref{sec:checking}): search, language models included, is untrusted; verdicts rest on small certificate checkers and a kernel, and for word problems on an audit in which Lean re-proves every verdict.
\item \textbf{An evaluation of the design} (\S\ref{sec:eval}): certificates for natural-language reasoning traces, first-error localization against direct judges, and ablations that tie each result to a principle.
\end{itemize}
To our knowledge this is the first treatment of natural-language reasoning traces as programs with a formal semantics and machine-checked verdicts.

\section{Overview}
\label{sec:overview}

We follow two traces through \oursys, a word problem and a short number-theory argument. Both are invented for this section; the programs are the ones we ran, and every verdict below is what the system returned. The first example shows the two obligations of a step, withdrawal, and what a library contributes. The second shows scopes, a cited law that is false, the final answer, and a step that our search leaves open and a language model, checked by Lean, then proves.

\subsection{A word problem: a right answer, a false step, and a jump}
\label{sec:ov-fruit}

\begin{figure}[t]
\small
\begin{minipage}[c]{0.35\linewidth}
\textbf{Problem.} Ally has 3 apples and a banana. She buys 2 oranges and eats the banana. How many oranges does she have now?

\medskip
\textbf{Trace.}\\
\textsf{s1}\; She starts with 3 apples.\\
\textsf{s2}\; She eats one of them, so 2 are left.\\
\textsf{s3}\; $3-1=2$.\\
\textsf{s4}\; So she has 2 oranges now.\\
\textsf{s5}\; The answer is 2.
\end{minipage}\hfill
\begin{minipage}[c]{0.63\linewidth}
\begin{lstlisting}[style=ore]
problem:
  import WordLib
  event buy @1 : Into oranges ally 2   # "buys 2 oranges"
  event eat @2 : Away bananas ally 1   # "eats the banana"
  fact ally.apples@0 = 3               # "has 3 apples"
  fact ally.bananas@0 = 1              # "and a banana"
  ask asked : ℚ := ally.oranges@2      # "How many oranges"
solution:
--- step 1
[s1] ally.apples@0 = 3                 # "starts with 3 apples"
--- step 2
[s2] ally.apples@2 = 2                 # "so 2 are left"
--- step 3
[s3] 3 - 1 = 2                         # "3 - 1 = 2"
--- step 4
[s4] since s2; s3, ally.oranges@2 = 2  # "So ... 2 oranges"
--- step 5
since s4, answer 2                     # "The answer is 2"
\end{lstlisting}
\end{minipage}

\medskip
\begin{tabular}{@{}llll@{}}
\toprule
step & obligation & verdict & evidence \\
\midrule
s1 & truth: $\mathit{apples}_0=3$ & \vF & \vC \\
s2 & truth: $\mathit{apples}_2=2$ & \vR, \vW & countermodel $\mathit{apples}_2=3$ \\
s3 & truth: $3-1=2$ & \vF & \vC \\
s4 & truth: $\mathit{oranges}_2=2$ & \vF under \textit{start\_zero}, \textit{inertia} & \vC \\
   & support: from s2, s3 and the events & \vR: a \vJ & countermodel $\mathit{oranges}_2=0$ \\
s5 & truth and support: $\mathit{asked}=2$ & \vF & \vCs \\
\bottomrule
\end{tabular}
\caption{A word problem, a trace with a right answer, its \ourlang program, and the verdicts. $x_n$ abbreviates \ore{ally.x@n}, the amount Ally holds at moment $n$. Answer checking accepts this trace and so does solving the problem again. \oursys reports that s2 is false and that s4, though true, does not follow from what it cites. Every other obligation has a checked proof, but the trace as a whole gets no certificate.}
\label{fig:ov-fruit}
\end{figure}

\paragraph{The program.} Figure~\ref{fig:ov-fruit} shows a problem, a five-step trace whose answer is right, the \ourlang program a model wrote for it, and what \oursys reports. The header of the program states the problem. Two \ore{event} lines say what happens between moments: after the first event Ally holds two more oranges, after the second one banana fewer. Two \ore{fact} lines give what the text gives, and \ore{ask} names the quantity asked for. The body has one line per step. A line is a claim, optionally preceded by the reason the step states: \ore{since s2; s3, p} claims $p$ and cites the lines labelled s2 and s3. The model that wrote the program wrote step~2 as the false claim it is. Nothing in the language lets it do otherwise: a line says what the step says, and whether it holds is not the writer's decision.

\paragraph{What the library adds.} The problem does not say how many oranges Ally starts with, or that her apples are still there after she eats a banana. A human reader supplies both without noticing. Here they come from \ourlib, which the program imports. The library defines the event predicates (\ore{Into a x q} relates $x$'s amount of $a$ before and after: the amount grows by $q$) and declares two \emph{assumptions}: \textit{start\_zero}, an amount the problem does not state is zero at the start, and \textit{inertia}, an amount no event changes stays what it was. Elaboration instantiates them where they apply: $\mathit{oranges}_0=0$, and $\mathit{apples}_2=\mathit{apples}_0$. They are assumptions, not laws, and a verdict that needs one says so.

\paragraph{Two obligations per step.} Each line owes that its claim follows from the \emph{reasoning world}, everything visible when the line is reached: the problem's facts, the library's instances, and the earlier lines still standing. This is the \emph{truth} obligation. A line with a stated reason owes a second one, \emph{support}: the claim follows from what the line cites and the library's definitions and laws alone.

Steps~1 and~3 are proved. Step~2 is refuted: the facts and \textit{inertia} give $\mathit{apples}_2=3$, and the countermodel the search returns is checked by evaluating every premise and the claim.

\paragraph{Withdrawal.} Because s2 is refuted it is \emph{withdrawn}: it does not join the reasoning world, and no later line may rest on it. Without this rule a false claim would sit among the premises of everything after it and whatever followed would be ``proved'' from a contradiction. In our evaluation, switching withdrawal off turns 921 refuted claims and answers into proved ones (\S\ref{sec:eval}).

\paragraph{True, and not supported.} Step~4 is where the two obligations part. Its claim is true: from $\mathit{oranges}_0=0$, the purchase and \textit{inertia}, Ally has two oranges at moment 2. The truth obligation is proved; its proof needs \textit{start\_zero} and \textit{inertia}, and the verdict names both: it holds under those assumptions. But the step says ``so'', and what it cites is s2 and s3: a withdrawn claim about apples and the equation $3-1=2$. From these and the laws of the events nothing fixes the number of oranges; the search returns a world that satisfies them in which she ends with none, and the checker confirms it. The support obligation is refuted. Step~4 is a \emph{jump}: the trace arrived at a true sentence by a route that does not lead there.

This is the distinction the paper is built on. A checker that asks only whether each sentence is true would pass s4; one that re-solves the problem would pass the whole trace. Separating the two obligations also disposes of a question every checker of this kind must answer: how much may the checker itself work out? For truth, everything: a claim is true or not given the whole problem. For support, only what the step cites. The same split governs the final answer. \ore{answer 2} is true because the asked quantity is 2, and it is supported because s4, which it cites, says so. A right answer that the trace never derived would be a jump at the last line, with no special rule for answers.

\paragraph{The verdict on the trace.} The first flagged step is s2, with its countermodel; s4 is reported as a jump; the trace gets no certificate. A trace gets a \emph{truth certificate} when every truth obligation is proved, and a \emph{full certificate} when every support obligation is proved as well. Both are relative to the named assumptions they use, and neither says anything about whether the program renders the text faithfully (\S\ref{sec:writing}).

\subsection{A number-theory argument: scopes, a false law, and an untrusted prover}
\label{sec:ov-divides}

\begin{figure}[t]
\small
\textbf{Problem.} Find all positive integers $n$ such that $n+1$ divides $n^2+1$.
\begin{lstlisting}[style=ore]
problem:
  ask n : ℕ where 0 < n with (n + 1) ∣ n ^ 2 + 1
solution:
--- step 0
for n ∈ asked:
  (n : ℤ) ^ 2 + 1 = ((n : ℤ) + 1) * ((n : ℤ) - 1) + 2     # "Note that n^2+1 = (n+1)(n-1)+2."
--- step 1
  since (∀ a b c : ℕ, a ∣ b + c → a ∣ c); (n + 1) ∣ n ^ 2 + 1,
        (n + 1) ∣ 2       # "A divisor of a sum divides each summand, so n+1 divides 2."
--- step 2
  since 0 < n, 2 ≤ n + 1                                   # "Since n is positive, n + 1 >= 2."
  suppose 2 < n + 1:                                       # "If n + 1 > 2,"
    ¬ (n + 1) ∣ 2                                          # "it could not divide 2,"
    contradiction                                          # "a contradiction."
  so n + 1 = 2                                             # "So n + 1 = 2,"
  so only n = 1                                            # "that is, n = 1."
end
--- step 3
(1 + 1) ∣ 1 ^ 2 + 1                                        # "Indeed 2 divides 2."
so answer {1}                                              # "So the answer is n = 1."
\end{lstlisting}
\begin{tabular}{@{}llll@{}}
\toprule
step & obligation & verdict & evidence \\
\midrule
0 & truth: the identity & \vF & \vC \\
1 & the cited law $\forall a\,b\,c,\ a\mid b+c\to a\mid c$ & \vR, \vW & countermodel $a=2,\ b=1,\ c=1$ \\
  & the cited fact $(n+1)\mid n^2+1$ & \vF & from the problem \\
  & truth: $(n+1)\mid 2$ & \vO; then \vF & a model's proof, checked by Lean \\
2 & the four claims and the contradiction & \vF & \vCs \\
3 & truth: $2\mid 2$ & \vF & by computation \\
  & answer: every solution is $1$; \ $1$ is a solution & \vF, supported & \vCs \\
\bottomrule
\end{tabular}
\caption{A number-theory argument and its program. The first error is at step~1: the law it cites is false, with a checked counterexample. The conclusion of that step is true; our search leaves it open, and a language model then supplies a proof that Lean accepts.}
\label{fig:ov-divides}
\end{figure}

\paragraph{Scopes.} The second trace (Figure~\ref{fig:ov-divides}) is a proof, and its program uses the rest of the core. \ore{ask n : ℕ where 0 < n with P} declares the asked set, the positive $n$ with $P(n)$. \ore{for n ∈ asked:} opens a \emph{frame}: inside it $n$ is an arbitrary member, and what the frame establishes leaves it at \ore{end} as its \emph{export}, here $\forall n\in\mathit{asked},\ n=1$. \ore{suppose} opens a frame for a refutation and exports the negation of its condition. Lines inside a frame are visible only there. This is the block structure of a programming language put to the use a proof puts it to, and the kernel keeps it as a stack of frames (\S\ref{sec:calculus}).

\paragraph{A reason that is itself a claim.} Step~1 cites a general law, that a number dividing a sum divides each summand. What a step cites, it asserts; so a cited proposition is an obligation of its own, judged against the background alone. The law is false, and the search finds $a=2$, $b=1$, $c=1$. A countermodel must be in \emph{general position}, so that it is not an artefact of a degenerate value: naturals are positive and the inequalities between the problem's quantities are strict. It is then checked by the kernel. The law is withdrawn, and step~1 is the first flagged step of the trace.

\paragraph{An open step, and an untrusted prover.} The conclusion of step~1, that $n+1$ divides 2, is true: it follows from the identity of step~0 and the problem's condition. Our search does not find the proof, and no countermodel exists, so the obligation stays \emph{open}. An open claim is neither accepted as proved nor withdrawn; it remains in the reasoning world, and the steps after it are judged relative to it. Open obligations are what stands between a correct proof and a certificate, and the design has a place for more search: whatever proposes a proof is untrusted, so anything may. We handed this one obligation, as a Lean theorem with the premises the calculus allows the step, to a small language model. It returned a nine-line proof at its first attempt, and Lean accepted it. Done for every open obligation of the correct olympiad traces of our evaluation, this raises the share proved from half to 96\% (\S\ref{sec:eval-h2v}).

\paragraph{The answer.} \ore{answer \{1\}} owes two obligations: every member of the asked set is in $\{1\}$, and $1$ is a member. Their truth is judged like any truth obligation, with the definition of the asked set in view. Their support is judged differently, and here the split between truth and support does real work. A true statement about the asked set follows from the definition alone, so if the definition were a premise of the support obligation, every right answer would count as supported, whatever the trace did; the checker would have solved the problem on the trace's behalf. In a support obligation the asked set is therefore abstract. That every member is $1$ must come from what the trace established about an arbitrary member, which is the export of the \ore{for} frame; that $1$ is a member may use the definition only at $1$, where step~3 has checked it. The same holds inside the frame: \ore{n ∈ asked} is all a step knows of $n$ unless it cites the defining property, as step~1 does, and then the citation is itself checked. An answer the trace did not derive is thus true and unsupported, a jump at the last line.

\subsection{What is trusted}
\label{sec:ov-trust}

\begin{figure}[t]
\centering\small
\begin{tabular}{@{}lll@{}}
\toprule
stage & done by & trusted? \\
\midrule
trace $\to$ program & a model, inside a harness (\S\ref{sec:writing}) & no; measured separately \\
program $\to$ obligations & the elaborator: the rules of \S\ref{sec:calculus}, the library (\S\ref{sec:libraries}) & yes \\
obligation $\to$ evidence & models, decision procedures, enumeration & no \\
evidence $\to$ verdict & certificate checkers and a kernel (\S\ref{sec:checking}) & yes \\
verdict, again & Lean re-proves it from the obligation alone & independent audit \\
\bottomrule
\end{tabular}
\caption{The path of a trace and what a verdict rests on.}
\label{fig:ov-trust}
\end{figure}

Figure~\ref{fig:ov-trust} summarizes the path. Two stages search and two stages decide. The model that writes the program and the procedures that look for proofs and countermodels are not trusted; a verdict depends on them only through what they hand to a checker. The elaborator is trusted: it defines which obligations a program owes, and \S\ref{sec:calculus} is its specification. The checkers are small. A proof in linear arithmetic over the rationals, which is what word problems need, comes with a Farkas certificate, a list of multipliers under which the premises sum to a contradiction, and checking it is a few hundred lines of code. Proofs that need the mathematical library are terms checked by a kernel for Lean's logic. For the word problems we add an audit that shares only the obligations with this path: each verdict is restated as a theorem that Lean proves with its own tactics.

The one stage no checker covers is the first. A certificate speaks about the program, and the distance between the program and the text is the reading of a model. We constrain that reading and measure it (\S\ref{sec:writing}), and we do not claim to have closed it.

\section{The \ourlang Calculus}
\label{sec:calculus}

This section defines the core of \ourlang: its syntax, the reasoning world a program acts on, the obligations each action owes, and the rule by which a refuted claim leaves the world. The surface language has more forms (chains of equalities, induction, ``without loss of generality'', and others), each defined by translation into the core (Appendix~\ref{app:sugar}). Library declarations are the subject of \S\ref{sec:libraries}; here a library is a set of propositions.

\subsection{Programs}
\label{sec:syntax}

\begin{figure}[t]
\small
\[
\begin{array}{@{}l@{\quad}r@{\ }c@{\ }l@{\qquad}l@{}}
\textit{term, prop., type} & t,\ p,\ T &&\text{in a notation compatible with Lean's}\\
\textit{label} & \ell\\
\textit{reason} & r &::=& \ell \mid p\\
\textit{basis} & R &::=& \epsilon \mid \kw{since}\ r_1;\ldots;r_m\kw{,}\\[3pt]
\textit{declaration} & d &::=& \kw{import}\ \mathcal D \mid \kw{given}\ \vec x:T \mid \kw{fact}\ p \mid \kw{def}\ g\,(\vec x:\vec T):T:=t\\
\textit{goal} & \gamma &::=& \kw{ask}\ x:T\ \kw{where}\ D\ \kw{with}\ P \mid \kw{ask}\ x:T:=t \mid \kw{prove}\ S\\[3pt]
\textit{frame head} & \eta &::=& \kw{assume}\ H \mid \kw{suppose}\ H \mid \kw{for}\ \vec x:\vec T\ \kw{with}\ H \mid \kw{for}\ \vec x\in\kw{asked}\hspace{-4em} &\\
 &&\mid& \kw{claim}\ S &\\
\textit{action} & a &::=& R\ p &\textit{claim}\\
 &&\mid& R\ \kw{obtain}\ \vec x:\vec T\ \kw{with}\ h &\textit{choice}\\
 &&\mid& \kw{let}\ x:=t &\textit{name}\\
 &&\mid& \eta\kw{:}\ \ b\ \ \kw{end} &\textit{frame}\\
 &&\mid& R\ \kw{split}\ H_1\mid\cdots\mid H_n\kw{:} &\textit{cases}\\
 &&& \quad\kw{case}\ H_1\kw{:}\ b_1\ \cdots\ \kw{case}\ H_n\kw{:}\ b_n\ \ \kw{end} &\\
 &&\mid& R\ \kw{answer}\ t &\textit{answer}\\
 &&\mid& \kw{opaque}\ q &\textit{gap}\\
\textit{body} & b &::=& \epsilon \mid [\ell]\ a\ \ \#\,q\ \ \ b\\
\textit{program} & \mathcal O &::=& d_1\ \ldots\ d_m\ \ \gamma\ \ \ b
\end{array}
\]
\caption{Core syntax of \ourlang. $q$ is a quotation of the step's text; labels and quotations take no part in the rules and are kept with every obligation. A claim has no keyword: it is its proposition, preceded by the basis $R$, the reason the step states, if it states one.}
\label{fig:core-syntax}
\end{figure}

Figure~\ref{fig:core-syntax} gives the core syntax. A program is a list of declarations, one goal, and a body. Terms, propositions and types are written in the notation of Lean, so the definitions and theorems of a mathematical library can be used by name; the language adds only the structure around them.

\emph{Declarations} state the problem: its objects (\kw{given}), what it says about them (\kw{fact}), and its definitions. \kw{import} brings in a library. The \emph{goal} is what the problem asks: to find all $x$ of a domain $D$ with a property $P$, to compute a quantity, or to prove a statement.

The \emph{body} has one entry per sentence of the trace. Every entry carries a quotation $q$ of the sentence it renders. A \emph{claim} is a proposition, optionally with a \emph{basis} $\kw{since}\ r_1;\ldots;r_m$, the reason the step states: each $r_i$ is the label of an earlier entry, or a proposition the step asserts in passing (``since $n$ is positive'') or recalls from the problem. A \emph{choice} introduces objects with a property (``take a prime $q$ dividing $n$''). A \emph{frame} is a scope: it opens with a head, contains a body, and closes at \kw{end}. A \emph{split} divides the argument into cases, each a frame. An \emph{answer} gives the result. And \kw{opaque} marks a sentence that asserts something no proposition of the language states; a program that uses it cannot be certified. No construct lets the writer say that a step is correct, or supply a proof.

\subsection{The reasoning world}
\label{sec:world}

Propositions are interpreted in the standard way. Fix the types and constants of the imported library; a \emph{valuation} assigns a value to every object in scope, and a proposition $p$ denotes a property of valuations. We write $\Gamma\models p$ when every valuation satisfying the list $\Gamma$ satisfies $p$.

The state of a run is the \emph{reasoning world} (Figure~\ref{fig:core-rules}, top). A \emph{frame} $\langle\vec x.\,H\mid E\rangle_\kappa$ has the objects $\vec x$ and the condition $H$ it was opened with, a kind $\kappa$ that records which head opened it, and the entries $E$ made inside it: claims $\ell{:}p$, chosen objects with their property $(\vec x,\ell{:}h)$, and names $x:=t$. The world $W$ is a stack of frames. Its bottom frame holds the \emph{knowledge} $\Sigma$: the declarations of the program, the definition of the asked set or quantity, and the instances the library contributes (\S\ref{sec:libraries}).

Three lists of premises are read off a world. The \emph{visible list} $V(W)$ is everything in the stack: the knowledge, the conditions of the open frames, and all entries. The \emph{conditions} $C(W)$ are those of the open frames. The \emph{standing premises} $B(W)$ are what any step may use without saying so: the conditions $C(W)$, the definitions, the defining property of every chosen or named object in scope, the domain $D$ of the question, and the \emph{background} $\mathcal B\subseteq\Sigma$, the definitions and laws of the library. The problem's own facts are not standing premises: a step that uses one says so, by stating the fact in its basis, as a careful reader would expect of ``since''.

When a frame closes, its entries disappear and one proposition takes their place, the frame's \emph{export}: what the frame established, stated without its local objects and under its condition. For a frame opened by \kw{assume} or \kw{for} with thesis $q$, the export is $\forall\vec x.\ H\to\exists\vec y.\,(\vec h\wedge q)$, where $\vec y$ are the objects chosen inside that $q$ mentions and $\vec h$ their properties, and $q$ is the announced statement of a \kw{claim} head or else the last claim of the frame. A frame opened by \kw{suppose} is a refutation and exports $\neg H$. Nothing else leaves a frame, so a line can never rest on something established under a supposition that has since been dropped.

\subsection{Obligations, evidence, verdicts}
\label{sec:obligations}

An \emph{obligation} is an entailment $\Gamma\models p$ that an action owes, tagged with its role. A \emph{truth} obligation has $\Gamma=V(W)$: the claim follows from the world it acts on. A \emph{support} obligation has $\Gamma=B(W)$ together with what the action cites: the claim follows from its stated reason. The remaining roles are truth or support obligations of particular propositions: existence for a choice, coverage for a case split, the thesis of a frame, the two halves of an answer, and, for a general law a step cites, truth against the background alone.

\emph{Evidence} for an obligation $\Gamma\models p$ is either a proof of it or a \emph{countermodel}, a valuation that satisfies $\Gamma$ and falsifies $p$. Evidence is produced by search we do not trust and is \emph{checked} (\S\ref{sec:checking}); only checked evidence counts. An obligation is \vF when a checked proof is at hand, \vR when a checked countermodel is, and \vO otherwise. The obligation of \kw{opaque} is open by definition.

Because a refuted claim is withdrawn, a run depends on which obligations have been refuted. We make this explicit: a \emph{refutation set} $\rho$ is a set of obligations, each with a checked countermodel, and the rules are relative to it. Nothing is circular here. The obligations of an action mention only the world before it, so a run is decided in order: the evidence found for one action fixes the world in which the next is run.

\begin{figure}[t]
\small
\[
\begin{array}{@{}r@{\ }c@{\ }l@{\qquad}r@{\ }c@{\ }l@{}}
E &::=& \epsilon\mid E,\ \ell{:}p\mid E,\ (\vec x,\ \ell{:}h)\mid E,\ x:=t & f &::=& \langle\vec x.\,H\mid E\rangle_\kappa\\
W &::=& f_m::\cdots::f_1::\langle\Sigma\mid E_0\rangle & C(W) &=& H_m,\ldots,H_1\\
V(W) &=& \Sigma,\ C(W),\ E_0,\ldots,E_m & B(W) &=& C(W),\ \mathit{defs}(W),\ \mathcal B\\[2pt]
\multicolumn{6}{@{}l@{}}{W\oplus_\rho c\ =\ W\ \text{ if the first obligation of the rule is in }\rho,\ \text{ and }\ \langle\vec x.H_m\mid E_m,\ c\rangle_\kappa::f_{m-1}::\cdots\ \text{ otherwise}}
\end{array}
\]
\begin{mathpar}
\inferrule*[left=Claim]{ }{W\vdash_\rho \ell:p\ \Rightarrow\ W\oplus_\rho(\ell{:}p)\ \triangleright\ [\,V(W)\models p\,]}
\and
\inferrule*[left=Claim-R]{A=\{\,q\mid \ell'\in\vec r,\ \ell'{:}q\in V(W)\,\}}{W\vdash_\rho \ell:\kw{since}\ \vec r\kw{,}\ p\ \Rightarrow\ W\oplus_\rho(\ell{:}p)\ \triangleright\ [\,V(W)\models p,\ \ B(W),A\models p\,]}
\and
\inferrule*[left=Law]{p=\forall\vec y.\,p'\ \text{with no free object}}{W\vdash_\rho \ell:\kw{law}\ p\ \Rightarrow\ W\oplus_\rho(\ell{:}p)\ \triangleright\ [\,\mathcal B\models p\,]}
\and
\inferrule*[left=Obtain]{\vec x\ \text{fresh}}{W\vdash_\rho \ell:\kw{obtain}\ \vec x\ \kw{with}\ h\ \Rightarrow\ W\oplus_\rho(\vec x,\ell{:}h)\ \triangleright\ [\,V(W)\models\exists\vec x.\,h\,]}
\and
\inferrule*[left=Name]{x\ \text{fresh}}{W\vdash_\rho \kw{let}\ x:=t\ \Rightarrow\ W\oplus_\rho(x:=t)\ \triangleright\ [\,]}
\and
\inferrule*[left=Open]{\vec x\ \text{fresh}}{W\vdash_\rho \kw{open}_\kappa\ \vec x.\,H\ \Rightarrow\ \langle\vec x.\,H\mid\epsilon\rangle_\kappa::W\ \triangleright\ [\,]}
\and
\inferrule*[left=Close]{q=\mathrm{thesis}(f)}{f::W\vdash_\rho \kw{close}\ \Rightarrow\ W\oplus_\rho\mathrm{export}(f)\ \triangleright\ [\,V(f::W)\models q\,]}
\and
\inferrule*[left=Split]{ }{W\vdash_\rho \kw{split}\ H_1\mid\cdots\mid H_n\ \Rightarrow\ W\ \triangleright\ [\,V(W)\models H_1\vee\cdots\vee H_n\,]}
\and
\inferrule*[left=Answer]{\Phi_T=[\,V(W)\models\kw{asked}\subseteq S,\ \ V(W)\models S\subseteq\kw{asked}\,]\\\\ \Phi_S=[\,B(W),A\models^{\circ}\kw{asked}\subseteq S,\ \ B(W),A,\mathit{def}_S\models^{\circ}S\subseteq\kw{asked}\,]}{W\vdash_\rho \kw{since}\ \vec r\kw{,}\ \kw{answer}\ S\ \Rightarrow\ W\ \triangleright\ \Phi_T\cat\Phi_S}
\and
\inferrule*[left=Gap]{ }{W\vdash_\rho \kw{opaque}\ q\ \Rightarrow\ W\ \triangleright\ [\,?\,]}
\and
\inferrule*[left=Run]{W\vdash_\rho o\Rightarrow W_1\triangleright\Phi_1\\ W_1\vdash_\rho\vec o\Rightarrow^{*}W_2\triangleright\Phi_2}{W\vdash_\rho o\cdot\vec o\Rightarrow^{*}W_2\triangleright\Phi_1\cat\Phi_2}
\end{mathpar}
\caption{The reasoning world and the rules of \ourlang, relative to a refutation set $\rho$. Read $W\vdash_\rho o\Rightarrow W'\triangleright\Phi$ as: in world $W$, operation $o$ leaves world $W'$ and owes the obligations $\Phi$. The first obligation of a rule is the truth obligation of what it adds, and $W\oplus_\rho c$ adds the entry $c$ to the top frame unless that obligation is in $\rho$: a refuted claim is withdrawn. The second obligation of \textsc{Claim-R} is the support obligation. $\mathit{defs}(W)$ are the definitions, the properties of the chosen and named objects in scope and the domain of the question; $\models^{\circ}$ is entailment with the asked set abstract; $\mathit{def}_S$ is the definition of the asked set at the elements of $S$.}
\label{fig:core-rules}
\end{figure}

\subsection{The rules}
\label{sec:rules}

Figure~\ref{fig:core-rules} gives the rules, as a judgment $W\vdash_\rho o\Rightarrow W'\triangleright\Phi$ on operations. Operations are the actions of Figure~\ref{fig:core-syntax} taken one at a time, with three that the syntax does not show: a frame $\eta\kw{:}\ b\ \kw{end}$ is run as $\kw{open}$, the body, $\kw{close}$, and a general law that a step cites is run as $\kw{law}$. A program is run from the world that holds its knowledge alone, and it means the obligations it accumulates.

The premises of the rules are bookkeeping, and none can fail: an operation always applies, whatever the truth of what it claims. This is what it means for a program to record the trace without judging it. In Figure~\ref{fig:ov-fruit}, \textsc{Claim} runs s2 in the world that holds the knowledge and s1, and owes $V(W)\models\mathit{apples}_2=2$. That obligation is refuted, so $\oplus_\rho$ leaves the world as it was. \textsc{Claim-R} then runs s4 with $A=\{3-1=2\}$, the one cited entry still visible, and owes truth, which is proved, and support, which is not.

\paragraph{Claims.} A claim owes its truth: \textsc{Claim}. If the step states a reason it also owes its support: \textsc{Claim-R}, whose second obligation has as premises the standing premises and the propositions of the cited entries that are still visible. An entry that was withdrawn, or that lies inside a closed frame, contributes nothing, so a step that rests on a refuted line loses that part of its reason. A reason given as a proposition is not a premise to be taken on trust. The step asserts it, so it is first a claim of its own: $\kw{since}\ r\kw{,}\ p$ with $r$ a proposition runs $r$ as a claim and then $p$ with $r$'s label in its basis. When $r$ is a universally quantified statement with no free object, a law the step appeals to, it is judged by \textsc{Law} against the background alone, since a general law owes nothing to the particulars of the problem. This is how the false law of Figure~\ref{fig:ov-divides} was caught.

\paragraph{Withdrawal.} There is one rule for a claim that is wrong, and it is part of how every entry is added. $W\oplus_\rho c$ adds $c$ to the world \emph{unless its truth obligation has been refuted}: a claim with a checked countermodel in the world it acts on is recorded with that countermodel and does not join the world. An open claim, neither proved nor refuted, does join it. The asymmetry is deliberate. A refutation is positive knowledge that the claim does not follow, and keeping the claim would let later steps be proved from it. An open claim may be true and merely unproved, and withdrawing it would make the steps that use it look unsupported for a reason that is ours and not the trace's. The price is that a world containing open claims may be inconsistent; \S\ref{sec:metatheory} shows that this is the only way it can become so.

Withdrawing a claim only when the knowledge entails its negation, as an earlier design of ours did, is too weak for mathematics: inside a frame for an arbitrary positive $n$, the claim $n^2\ge2n$ fails at $n=1$, yet its negation is not entailed, and it would stay in the world for later steps to use. On word problems the two conditions coincide, as the knowledge fixes every quantity (Proposition~\ref{prop:categorical}).

\paragraph{Frames, choices, cases.} \textsc{Open} pushes a frame and owes nothing; a supposition is not a claim. \textsc{Close} pops the frame, adds its export to the frame below, and owes the frame's thesis from inside it: the announced statement for a \kw{claim} head, a contradiction for \kw{suppose}, and nothing new when the thesis is the frame's own last claim. \textsc{Obtain} owes existence and adds the objects with their property; the property is then a standing premise wherever the objects are in scope, since it is what they were chosen to satisfy. \textsc{Split} owes that the cases cover. Each case is then a frame, and after the group the world holds what each case exported. \textsc{Name} owes nothing: a name abbreviates a term, and its defining equation is a standing premise. A choice or a split that states a reason owes support as \textsc{Claim-R} does; the figure shows them without one.

\paragraph{The answer.} The goal \kw{ask} declares a set, $\kw{asked}=\{x:T\mid D\,x\wedge P\,x\}$, and \textsc{Answer} owes that the answer $S$ is this set, as two inclusions. Each has a truth and a support obligation, and the two treat the definition of \kw{asked} differently. For truth the definition is in $\Sigma$, hence in $V(W)$: an answer is right or wrong given the whole problem, and so is any step that uses the problem's condition without saying so. For support the definition is withheld, and we write $\models^{\circ}$ for entailment in which \kw{asked} is an abstract set. This is a necessity and not a convention: a true statement about \kw{asked} follows from its definition alone, so with the definition among its premises a support obligation would hold for every right answer, whatever the trace had done. With \kw{asked} abstract, $\kw{asked}\subseteq S$ can only come from what the trace proved of an arbitrary member, the export of its \kw{for} frame. The converse inclusion says that particular values are solutions, and may use the definition at those values, where the trace has verified it. A step inside the frame is in the same position: for support it knows of $x$ only that $x\in\kw{asked}$, unless it cites the defining property, and then the citation is checked as a claim. For a computed question (\kw{ask} $x:=t$) the asked quantity is a name for $t$, and the answer $v$ owes the single claim $t=v$, with truth and support as for any claim. For a goal $\kw{prove}\ S$ there is no answer: the body ends by owing $S$ as a claim that cites the last entry of the bottom frame.

\paragraph{Partial operations.} A claim whose terms use an operation that is not defined everywhere (a quotient, a root) owes in addition a truth obligation for each definedness condition, such as $b\neq0$ for $a/b$; the figure omits these.

\paragraph{Countermodels in general position.} A claim that fails only at a degenerate value the text plainly does not intend should not be refuted by it, so a countermodel must be in \emph{general position}: natural-number objects are positive and the order constraints among the problem's quantities hold strictly. This restricts evidence only: it can leave open an obligation that an unrestricted search would refute, and never makes a refutation wrong.

\subsection{Flags, jumps, and certificates}
\label{sec:verdicts}

A step is \emph{in error} when one of its truth obligations is refuted. The \emph{first error} of a trace is its first such step, and it comes with a countermodel. A step is \emph{unresolved} when one of its truth obligations is open, or when it is \kw{opaque}: nothing has been established about it either way. A step whose truth obligations are proved and whose support obligation is not is a \emph{jump}. A jump is not an error: the sentence is true. It is reported apart, with the countermodel of the support obligation when there is one. How unresolved steps count when a single wrong step has to be named is a matter of scoring and not of semantics; \S\ref{sec:eval} states the rule we use.

A trace has a \emph{truth certificate} when every truth obligation of its program is proved; no claim is then withdrawn and none is open. It has a \emph{full certificate} when every support obligation is proved as well. Both are relative to the knowledge $\Sigma$, and so to the assumptions of the library that $\Sigma$ contains; \S\ref{sec:libraries} makes those explicit.

\section{What a Certificate Establishes}
\label{sec:metatheory}

The rules of \S\ref{sec:calculus} are deterministic: given a refutation set, a program has one run and one list of obligations. This section states what follows when the obligations are discharged. $\Sigma$ is the knowledge of the program, and a refutation set is \emph{sound} when every obligation in it has a countermodel. Proofs are inductions on the run, on paper, in Appendix~\ref{app:proofs}.

\paragraph{Soundness.} Entries of a world are consequences of the knowledge and of the conditions under which they were made.

\begin{theorem}[Soundness]
\label{thm:soundness}
Let $\rho$ be sound and let $W=f_m::\cdots::f_1::\langle\Sigma\mid E_0\rangle$ be a world reached by a run in which every truth obligation owed so far is proved or is in $\rho$. Then for every $i$ and every claim $p$ among the entries of frame $f_i$,
\[
\Sigma,\ H_1,\ldots,H_i,\ D\ \models\ p ,
\]
where $D$ lists the properties of the objects chosen or named before $p$ in these frames; and each such object exists, in that its property is satisfiable given $\Sigma$, the conditions and the properties before it. A claim that mentions no chosen object follows from $\Sigma,H_1,\ldots,H_i$ alone. In particular every export that reaches the bottom frame holds in every valuation that satisfies the knowledge.
\end{theorem}

\begin{corollary}[Truth certificate]
\label{cor:truth}
If a program has a truth certificate, then every claim of its trace holds in every valuation of the knowledge that satisfies the conditions of the frames around it, and its answer is the asked set.
\end{corollary}

\paragraph{Consistency.} A proof from contradictory premises proves nothing about the reasoning. The calculus cannot produce one as long as it decides what it meets.

\begin{corollary}[Consistency]
\label{cor:consistency}
Under the hypotheses of Theorem~\ref{thm:soundness}, $V(W)$ is satisfiable if and only if $\Sigma,C(W)$ is. In particular, if the knowledge is satisfiable, the world outside every frame is satisfiable at every point of the run.
\end{corollary}

Inside a \kw{suppose} frame the world may be unsatisfiable, and should be. The hypothesis excludes open obligations: an open claim joins the world without a proof, and if it is false the world may become inconsistent. Open obligations are thus the single way a run can leave the consistent worlds, and withdrawal is what makes the hypothesis attainable, since without it a refuted claim would have to be kept. The negative control of \S\ref{sec:checking} is its empirical counterpart: none of the 28{,}224 proved obligations of the word-problem run has contradictory premises (101 had under our earlier rule).

\paragraph{Support.} A support obligation says more than truth, and what it adds is a derivation.

\begin{theorem}[Support]
\label{thm:support}
Suppose a program has a full certificate. Then every claim $p$ that states a reason follows from the standing premises at its position and the claims it cites: $B(W),A\models p$. Consequently the relation ``$\ell$ cites $\ell'$'' on the entries of the program is a well-founded graph, and every entry is entailed by the standing premises at its position together with the \emph{sources} it is reachable from, the entries that state no reason: claims the trace makes outright, propositions it asserts in passing, and the exports of frames.
\end{theorem}

The graph is the \emph{dependency structure} of the trace: for each sentence, what the text says it rests on, confirmed by the certificate. It is what distinguishes our verdict from that of a prover that establishes the final claim by its own route. A jump is a missing edge: a true entry that its cited predecessors do not entail.

For the answer, support has the consequence announced in \S\ref{sec:rules}.

\begin{proposition}[The answer is derived, not solved]
\label{prop:answer}
If the support obligations of \kw{answer}~$S$ are proved, then $\kw{asked}\subseteq S$ follows from the entries the answer cites and the standing premises under every interpretation of \kw{asked} as a set. If instead the definition of the asked set were a premise of support, then for a problem of the form ``find all $x$ such that $P(x)$'' the support obligations of the correct answer would hold in every program, whatever it cites.
\end{proposition}

\paragraph{Categorical knowledge.} For word problems the knowledge, with the library's assumptions, determines the value of every quantity.

\begin{proposition}[Withdrawal on categorical knowledge]
\label{prop:categorical}
Suppose $\Sigma,C(W)$ has exactly one valuation $v$, and $W$ satisfies the hypotheses of Theorem~\ref{thm:soundness} and has no chosen objects. Then for every proposition $p$ over the quantities of $\Sigma$: $V(W)\not\models p$ if and only if $\Sigma,C(W)\models\neg p$; and a truth obligation $V(W)\models p$ is valid when $p$ holds at $v$ and has $v$ as a countermodel otherwise.
\end{proposition}

So on a word problem a claim is withdrawn exactly when the problem contradicts it, the countermodel is the solution of the problem, and truth is decided by evaluation: a word problem is the easy case of the same calculus. Support obligations are not categorical, since their premises are a part of the world; the countermodel of a jump agrees with the cited lines but not with the solution of the problem.

\paragraph{Libraries and assumptions.} The rules never inspect a proposition beyond its place in a frame, so nothing above depends on the library.

\begin{proposition}[Library independence]
\label{prop:library}
Theorems~\ref{thm:soundness} and~\ref{thm:support} and their corollaries hold for every library. If the knowledge is $\Sigma=\Sigma_0,\mathcal A$, with $\mathcal A$ the instances of the library's assumptions, then every conclusion holds in the form $\Sigma_0,\mathcal A'\models\cdots$ for the set $\mathcal A'\subseteq\mathcal A$ of instances that the proofs of the certificate use. An instance of a library theorem whose body has a truth certificate is entailed by the instances of the library's definitions; a certificate is relative to the library's definitions, laws and assumptions, and not to its theorems.
\end{proposition}

A certificate is thus a conditional statement with its conditions listed: none for a mathematical argument over proved theorems, and for a word problem the conventions of its reading.

\section{Domain Libraries}
\label{sec:libraries}

The calculus fixes how reasoning is checked and says nothing about what a domain knows. A word problem does not say that the cost of an order is the price times the count, that a group's total is the sum over its members, or that Ally's apples are still there after she eats a banana. In \oursys this knowledge is a \emph{library}, written in \ourlang. For mathematics the library is Mathlib, and the same calculus runs over it unchanged.

\subsection{Three kinds of knowledge}
\label{sec:lib-kinds}

Implicit knowledge is not all of one kind, and a checker that treats it alike hides what its verdicts rest on. A \emph{definition} says what a quantity is: the cost of an item is its price times its count. A \emph{theorem} follows from the definitions, and in \ourlang its proof is a body of reasoning actions, checked by the calculus of \S\ref{sec:calculus} like any program. An \emph{assumption} is neither: that an amount the problem does not mention starts at zero, that nothing changes except what the story says changes, that an item bought is one item unless a count is given. These are conventions of reading, usually right and sometimes wrong, and the text never states them. A library declares them by name, and a verdict that uses one holds under it (Proposition~\ref{prop:library}).

\subsection{The library language}
\label{sec:lib-lang}

\begin{figure}[t]
\small
\[
\begin{array}{@{}l@{\quad}r@{\ }c@{\ }l@{}}
\textit{library} & \mathcal D &::=& \kw{library}\ \textit{name}\ \ \ \delta_1\ \ldots\ \delta_n\\
\textit{declaration} & \delta &::=& \kw{kind}\ K\,[(\vec a)]\ [\kw{extends}\ K_0]\ \kw{where}\ f_1\ \ldots\ f_j:T\\
 &&\mid& \kw{def}\ K.f\ (o:K):T:=t \mid \kw{def}\ g\ (\vec x:\vec T):T:=t\\
 &&\mid& \kw{def}\ P\ (\vec x:\vec T)\ (s\ t:\mathrm{Moment}):\mathrm{Prop}:=p\\
 &&\mid& \kw{theorem}\ u:\forall o:K,\ p:=b\\
 &&\mid& \kw{law}\ u:\forall o:K\,[(\vec a)],\ [\,\forall\,\vec\imath\in o,\ ]\ [\,\forall a:S,\ ]\ p\\
 &&\mid& \kw{assumption}\ u:\forall o:K,\ p \mid \kw{assumption}\ u:\forall\vec x,\ G\to p\\[3pt]
\textit{in a program} & d &::=& \cdots \mid \kw{given}\ o:K(\vec t)\ [\kw{with}\ \vec u] \mid \kw{event}\ e\ @n:P\ \vec t
\end{array}
\]
\begin{lstlisting}[style=ore]
assumption start_zero : ∀ (x : Holder) (a : Attr), Unstated x.a → x.a@0 = 0     # guarded assumptions
assumption inertia : ∀ (x : Holder) (a : Attr) (s t : Moment), Unchanged x.a s t → x.a@t = x.a@s

kind Rect where length width : ℚ
@[irreducible] def Rect.perimeter (o : Rect) : ℚ := o.length + o.width + o.length + o.width
theorem geo.perim : ∀ o : Rect, o.perimeter = 2 * o.length + 2 * o.width :=   # a theorem, with its body
  since Rect.perimeter,
    o.perimeter = o.length + o.width + o.length + o.width = 2 * o.length + 2 * o.width

kind Group extends Whole where count : ℚ
law agg.sum : ∀ g : Whole, ∀ a : Attr, g.a = ∑ m ∈ g, m.a          # over members and attributes
\end{lstlisting}
\caption{The declarations of a library, and lines of \ourlib that show each. A \kw{kind} gives an object its quantities; a kind may take arguments (the members of a group, the units of a process) and extend another. $x.a@n$ is the amount of $a$ that $x$ holds at moment $n$.}
\label{fig:lib}
\end{figure}

Figure~\ref{fig:lib} gives the declarations. A \kw{kind} is a sort of object with its quantities: a program declares \ore{given plot : Rect} and may then write \ore{plot.length}. A kind may extend another, and may take arguments that the declaration of an object supplies, the members of a group (\ore{given kids : Group(ann, ben, cy)}) or the units of a process. A \kw{def} introduces a further quantity from the others, a function that the words of a step name (\ore{per}, \ore{times}), or an \emph{event predicate}, a relation between the amounts an object holds before and after something happens; a definition marked \ore{@[irreducible]} is visible only to the theorems proved from it. A \kw{theorem} states a property of every object of a kind and proves it by a body: checking the library turns each theorem into a program whose knowledge is the kind's definitions, and the library is accepted when every theorem has a truth certificate. A library is thus checked once, by the rules and checkers that check the traces using it.

The remaining declarations are asserted without proof. A \kw{law} holds at every object it matches, and may quantify over the arguments of a kind and over attribute names, which the knowledge about groups and chains of units needs. An \kw{assumption} holds only where it is \emph{taken}: by name in the declaration of an object (\ore{given pen : Item with ax_one_item}), or where a guard on the program's declarations holds, as \textit{start\_zero} applies to an amount for which the program states no start. The two have the same logical standing and differ in honesty about scope: a law is meant to hold in every problem, an assumption is a default that a problem may contradict, and making its use visible is what allows a verdict to name it.

\subsection{Elaboration over a library}
\label{sec:lib-elab}

A program that imports a library is elaborated over it into a program of the core: each object contributes its quantities and each declaration its \emph{instances}, propositions that join the knowledge $\Sigma$. One rule fixes where a declaration applies: \emph{a statement has an instance at an object exactly when every quantity of its right side exists there, and the instance makes the quantities of its left side exist}; the instances of a program are the least set closed under this rule. A group thus has a total of exactly the attributes its members have, and the result does not depend on the order of declarations. The instances of definitions, theorems, laws, event predicates and assumptions taken by name form the background $\mathcal B$ that every support obligation may use. The instances of guarded assumptions are in $\Sigma$ but not in $\mathcal B$: they are visible to truth and enter support only when cited, which is why the step of Figure~\ref{fig:ov-fruit} that concludes how many oranges Ally has is true and unsupported.

\subsection{\ourlib and Mathlib}
\label{sec:wordlib}\label{sec:lib-math}

\begin{table}[t]
\caption{\ourlib, and what it contributes to the 302 programs of the word-problem evaluation (\S\ref{sec:eval}).}
\label{tab:wordlib}
\small
\begin{tabular}{@{}l>{\raggedright\arraybackslash}p{.5\linewidth}rr@{}}
\toprule
declaration & what it covers & declared & instances \\
\midrule
\kw{kind} & items, orders, sales; processes, crews, chains of units; spans; shapes; groups, batches & 15 & \\
\kw{def} (quantity) & cost, revenue, profit, amount, area, volume, \ldots & 15 & 435 \\
\kw{theorem} & span, perimeter of a rectangle and of a square & 3 & 12 \\
\kw{law} & sums, shares and counts over members; unit names; chains of rates & 16 & 1{,}069 \\
\kw{assumption}, by name & a count of one; no discount, tax or fee & 5 & 160 \\
\kw{def} (event) & transfer, gain, loss, equal share, purchase, sale, \ldots & 9 & 619 \\
\kw{assumption}, guarded & \textit{start\_zero}, \textit{inertia} & 2 & 117 \\
\kw{def} (function) & \ore{times}, \ore{total}, \ore{per}, \ore{conv}, \ldots; 21 unit constants & 8 & \\
\bottomrule
\end{tabular}
\end{table}

\ourlib is the library for arithmetic word problems (Table~\ref{tab:wordlib}). Over the 302 programs of our evaluation it contributes 2{,}412 instances, against 1{,}582 facts that the programs state from the problem text: a program states what the problem says, and what the problem leaves to the reader comes from the library. Writing the library in the language forced a classification we had not made before. Of its nineteen ``laws'' about a single object, fifteen are definitions, three are theorems with one-line bodies once the natural definition is stated, and one is a convention. The sixteen statements about members, chains and units remain laws: a body cannot yet quantify over the members of a kind's argument, so they count, with the assumptions, as what a certificate is relative to.

For mathematical arguments the library is Mathlib~\cite{mathlib}: the kernel of \S\ref{sec:checking} loads it, checks that every term and proposition of a program is well typed against it, and checks proofs that appeal to its theorems. It consists of definitions and theorems only, so a certificate over it is relative to no assumption. One calculus serves both domains (Proposition~\ref{prop:library}), and the difference lies in the libraries: over \ourlib the knowledge is categorical and truth is decided by evaluation (Proposition~\ref{prop:categorical}), while over Mathlib a truth obligation may need a proof nobody has written down.

\section{Checking and the Trusted Base}
\label{sec:checking}

A run of the calculus leaves a list of obligations. They are decided under one rule: \emph{search is not trusted and checking is}. Whatever finds a proof or a countermodel, a model, a decision procedure, an enumeration, hands it to a checker that knows nothing of how it was found, and the verdict is the checker's.

\paragraph{Evidence.} An obligation $\Gamma\models p$ is a statement in the logic of Lean~4 over the imported library, and three forms of evidence settle it. \emph{Certificates of decision procedures}: for linear arithmetic over the rationals, the fragment of word problems, a Farkas certificate gives non-negative multipliers under which the premises and the negated goal sum to an absurdity; finding them is a simplex computation and checking them is one linear combination in exact arithmetic. Propositional structure, equality and integer arithmetic have certificates of the same character, each with its own checker. \emph{Proof terms}: an obligation that needs a theorem of the mathematical library, or an argument no procedure finds, is settled by a term checked by a kernel for Lean's logic, an independent implementation in Rust derived from \texttt{nanoda}~\cite{nanoda} that loads all of Mathlib. A term may come from a library theorem, from a procedure, or from a language model asked to prove the obligation; a model's proof counts only if the kernel accepts it. \emph{Countermodels}: a refutation is a valuation in general position (\S\ref{sec:rules}), checked by evaluating every premise and the goal in exact arithmetic.

\paragraph{What is trusted.} A verdict rests on three things. The first is the \emph{elaborator}, which turns a program into obligations by the rules of \S\ref{sec:calculus} and \S\ref{sec:lib-elab}; it is the largest trusted component, this paper is its specification, and its output is inspectable: every obligation is a statement with its premises listed. The second is the \emph{checkers}: a few hundred lines for each certificate format and a kernel of about thirteen thousand (Appendix~\ref{app:checking}). None of the search is trusted: a wrong certificate is rejected and a missing one leaves the obligation open. The third is the \emph{library}, to the extent of its unproved statements: none beyond the axioms of Lean for Mathlib, and the laws and assumptions of \ourlib, which certificates name. One boundary should be stated exactly: arithmetic certificates are checked by the arithmetic checker and are not translated into kernel terms, so the trusted base is the kernel together with the certificate checkers.

\paragraph{An independent audit.} Small checkers are still code we wrote. For the word problems we check every verdict a second time by a path that shares only the obligations: each verdict is restated as a theorem of Lean~4 with Mathlib, a proved obligation with its premises as hypotheses and a refuted one as a statement about its countermodel, and Lean proves it with its own tactics, without reading our certificates. All 43{,}379 proofs and 1{,}088 refutations of truth obligations pass, as do the verdicts on support obligations. A negative control restates each proved obligation with its goal negated, which is provable exactly when the premises are contradictory; none of the 28{,}224 is. Appendix~\ref{app:checking} gives the details and what the audit does not cover.

\section{Autoformalizing Traces}
\label{sec:writing}

The passage from a trace to its program is the one stage outside the calculus. Following what has become standard practice in autoformalization~\cite{autoformalization,draftsketchprove} and in systems that formalize reasoning step by step~\cite{dtv,safe,vericot}, we use a language model to write the program, which we call the \emph{writer}. Autoformalization is not the subject of this paper: we do not solve it, we constrain it. The writer is asked to transcribe and not to verify. Every entry quotes the sentence it renders, and the elaborator rejects a quotation that is not in its step; the writer cannot mark a step correct or supply a proof (\S\ref{sec:syntax}); and a sentence the language cannot state becomes \kw{opaque}, an explicit gap, instead of an approximate rendering. The writer never sees a label. For word problems the header is written from the problem alone and audited, and the steps are written against a view in which a quantity not yet revealed appears without its value, because a model shown a step that computes with a wrong number tends to read the number as some other quantity for which the arithmetic works, and so repairs the error in transcription.

Steps of word problems compute and rarely say what they rest on. For these traces the basis of a claim is determined from its computation: the entries that reveal the quantities it reads. A jump on a word problem is therefore a step that uses a value nothing before it has given; in mathematical traces the basis is what the text states, as in Figure~\ref{fig:ov-divides}. A certificate speaks about the program; the distance to the text remains a model's reading (\S\ref{sec:conclusion}).

\section{Evaluation}
\label{sec:eval}

We evaluate \ourlang and \oursys along five research questions.
\begin{itemize}
\item \textbf{RQ1 (expressiveness).} Can natural-language reasoning traces be written in \ourlang?
\item \textbf{RQ2 (decidability).} Can the resulting obligations be decided, with evidence that is checked?
\item \textbf{RQ3 (design).} Does each principle of the language account for part of the outcome?
\item \textbf{RQ4 (localization).} How do the verdicts compare with those of models that judge a trace directly?
\item \textbf{RQ5 (certification).} What does it take to certify olympiad proofs?
\end{itemize}

\paragraph{Benchmarks and labels.} \emph{GSM300} is 300 solution traces of GSM8K word problems from MR-GSM8K~\cite{mrgsm8k}; 165 contain an error and 135 are correct. \emph{H2V} is the 41 number-theory proofs of Hard2Verify~\cite{hard2verify}, olympiad-level arguments of which 30 contain an error. Each trace has a label naming its first wrong step or saying there is none. We use adjudicated labels. A label was re-examined where our evidence contradicted it and changed only where the text shows that the labelled step is not the first false one (35 traces of GSM300, 8 of H2V); all systems are scored against the same labels.

\paragraph{Programs.} Programs are written as in \S\ref{sec:writing}, by Claude Haiku~5.5 for GSM300 (302 programs, two problems having two accepted readings) and by Claude Sonnet~5.5 for H2V. GSM300 runs over \ourlib and H2V over Mathlib; language, elaborator and rules are the same.

\paragraph{Metric.} A system names the first wrong step of a trace or says the trace is correct. A wrong trace is \emph{located} when the named step is the labelled one, a correct trace is \emph{kept} when no step is named, and \emph{exact} is their sum. For both benchmarks \oursys names the first error of \S\ref{sec:verdicts}, the first step with a refuted obligation; unresolved steps are not named.

\subsection{RQ1: Expressiveness}
\label{sec:eval-express}

The 300 word-problem programs contain 3{,}735 entries for 2{,}219 steps, of which five, in four programs, are \kw{opaque}: sentences the writer could not state. The 41 olympiad programs contain 2{,}764 claims, 201 choices and 629 frames for 393 steps, and 33 \kw{opaque} entries. The core of \S\ref{sec:calculus} with the surface forms of Appendix~\ref{app:sugar} was enough to write both kinds of text, from two-line calculations to proofs with nested case analyses and induction; the gaps are few and count against us, since an opaque step is never certified.

\subsection{RQ2: Deciding obligations with checked evidence}
\label{sec:eval-decide}

\begin{table}[t]
\caption{Obligations and their verdicts. For GSM300 the counts are truth obligations of all 302 programs; for H2V, the obligations that count toward verdicts.}
\label{tab:obligations}
\small
\begin{tabular}{@{}lrrrr@{}}
\toprule
 & obligations & proved & refuted & open \\
\midrule
GSM300, truth & 44{,}472 & 43{,}379 & 1{,}088 & 5 \\
GSM300, support & 3{,}671 & 2{,}527 & 1{,}139 & 5 \\
H2V & 4{,}187 & 2{,}092 & 58 & 2{,}037 \\
H2V, with model-written proofs (\S\ref{sec:eval-h2v}) & 4{,}187 & 3{,}264 & 58 & 865 \\
\bottomrule
\end{tabular}
\end{table}

Table~\ref{tab:obligations} gives the verdicts. On the word problems the question has a clean answer: of 44{,}472 truth obligations five are open, all of them \kw{opaque} entries. Every proof carries a certificate accepted by the arithmetic checker, and every refutation a countermodel accepted by evaluation. This is Proposition~\ref{prop:categorical} at work: the knowledge of a word problem is categorical, so truth is decided. Elaboration takes 0.6 seconds and deciding all obligations eleven seconds on eight cores.

The independent audit of \S\ref{sec:checking} confirms every one of these verdicts: Lean re-proves the 43{,}379 proofs and 1{,}088 refutations of truth obligations and the 2{,}527 proofs and 1{,}139 refutations of support obligations from their statements alone. Its negative control finds no proof from contradictory premises.

\paragraph{Certificates.} All 135 correct traces of GSM300 receive a truth certificate: every obligation of the program is proved, and the proofs are confirmed by Lean. 102 of them receive a full certificate. To our knowledge these are the first machine-checked certificates of the step-by-step correctness of natural-language reasoning traces, as opposed to proofs of their final claims. Two wrong traces also receive a truth certificate; \S\ref{sec:eval-judges} discusses them.

On the olympiad proofs the built-in search leaves half of the obligations open and certifies no trace; \S\ref{sec:eval-h2v} shows what a language model used as a prover changes.

\subsection{RQ3: The contribution of each design principle}
\label{sec:eval-principles}

Each design principle of \S\ref{sec:intro} can be switched off, and on GSM300 a full run costs seconds (Table~\ref{tab:ablation}).

\begin{table}[t]
\caption{GSM300 with one element of the design removed. Certificates are truth certificates among the 135 correct traces.}
\label{tab:ablation}
\small
\begin{tabular}{@{}lrrrl@{}}
\toprule
run & exact & kept & certificates & what else changes \\
\midrule
\oursys & 289 & 135 & 135 & \\
without the library & 88 & 13 & 13 & 122 correct traces flagged \\
without assumptions & 251 & 101 & 101 & 34 correct traces flagged \\
without withdrawal & 289 & 135 & 135 & 921 false claims and answers proved \\
without support & 289 & 135 & 135 & 88 jumps not seen \\
\bottomrule
\end{tabular}
\end{table}

\paragraph{The library.} Without \ourlib, programs contain only what the problem states, and 122 of the 135 correct traces can no longer be certified: the knowledge a reader brings to a word problem is most of what makes its solution follow.

\paragraph{Named assumptions.} Removing only the assumptions costs 34 certificates, and the verdicts say which: the system reports for every proved obligation the assumptions its proof needs, and these are the same 34 traces. Eighteen certificates rest on \textit{start\_zero}, eleven on a count of one, and thirteen or fourteen on each of the absent discount, tax and fee. A quarter of the correct traces are thus correct \emph{under a convention}. A checker that built these conventions in would report the same 135 certificates and could not say which of them depend on a reading the problem does not state.

\paragraph{Withdrawal.} The first error of a trace does not depend on withdrawal, by definition, and the first three columns do not move. What moves is everything after the first error. With refuted claims kept in the world, 921 claims and answers that are refuted in the main run become proved, in 161 programs: they follow from an earlier false claim. Without withdrawal a verdict after the first error means nothing. The rule of \S\ref{sec:rules} also matters against our earlier rule, which withdrew a claim only when the knowledge entails its negation: under that rule Lean's control proves 101 negated obligations, exposing 226 proofs from inconsistent worlds, and under the present rule none (\S\ref{sec:metatheory}).

\paragraph{Support.} A checker of truth alone reports the same first errors and misses every jump. There are 88 jumps in 70 traces, and 33 of the 135 correct traces contain one: their answers are right and every sentence is true, and at some step a value is used that nothing earlier provides (\S\ref{sec:writing}). Answer checking, re-solving and sentence-by-sentence truth all accept these traces; that a jump can be detected and exhibited, with a countermodel showing how the cited steps leave the conclusion undetermined, is new.

\subsection{RQ4: First-error localization against direct judges}
\label{sec:eval-judges}

\begin{table}[t]
\caption{First-error results under adjudicated labels. Exact is located plus kept. The direct judges read the problem and the trace and return a first wrong step or ``correct''.}
\label{tab:main}
\small
\begin{tabular}{@{}lcccccc@{}}
\toprule
 & \multicolumn{3}{c}{GSM300 (165 wrong, 135 correct)} & \multicolumn{3}{c}{H2V (30 wrong, 11 correct)} \\
\cmidrule(lr){2-4}\cmidrule(lr){5-7}
system & located & kept & exact & located & kept & exact \\
\midrule
Opus 5.5 & 150 & 133 & 283 & 18 & 11 & 29 \\
Sonnet 5.5 & 127 & 133 & 260 & 18 & 11 & 29 \\
Haiku 5.5 & 128 & 132 & 260 & 17 & 11 & 28 \\
Gemma 4 31B & 152 & 130 & 282 & 13 & 11 & 24 \\
Qwen3.8 2.4T & 151 & 129 & 280 & 20 & 11 & 31 \\
GLM-5.3 & 144 & 133 & 277 & 15 & 11 & 26 \\
DeepSeek V4 Pro & 150 & 123 & 273 & 19 & 11 & 30 \\
\midrule
\oursys & \textbf{154} & \textbf{135} & \textbf{289} & \textbf{25} & \textbf{11} & \textbf{36} \\
\bottomrule
\end{tabular}
\end{table}

Table~\ref{tab:main} compares \oursys with seven language models used as judges. A judge returns an opinion and \oursys returns evidence, so the comparison is not the claim of the paper; it answers a fair question, whether insisting on checked evidence costs accuracy. It does not. On GSM300 \oursys is exact on 289 traces against 283 for the strongest judge, with programs written by Haiku~5.5, which as a judge reaches 260. It raises no alarm on a correct trace; every judge raises some. On H2V it is exact on 36 traces against 31, and locates 25 of the 30 first errors against 20, with programs written by Sonnet~5.5, which as a judge locates 18. Each error it reports comes with a countermodel that a reader can evaluate.

\paragraph{Where it is wrong.} On GSM300, \oursys misses three wrong traces and names a step before the labelled one in three and after it in five. Two of the missed traces have a truth certificate: every claim of the program is true, and the program does not render the error of the trace. These are failures of transcription, which a certificate cannot see (\S\ref{sec:writing}). On H2V, four errors are missed and one is named late; in these traces no obligation of the labelled step is refuted.

\paragraph{Why unresolved steps are not named.} Naming the first step that is refuted \emph{or} unresolved would, on H2V, name a step in every trace, the 11 correct ones included, and locate 3 errors: an open obligation is the normal condition of an olympiad step and says nothing about its truth. On GSM300 it would add three located traces in which an \kw{opaque} entry sits at the labelled step. We use the strict rule for both: only a refutation is evidence of an error.

\subsection{RQ5: Certifying olympiad proofs}
\label{sec:eval-h2v}

On H2V the built-in search of \oursys does half of what it does on word problems. It finds errors: 58 obligations are refuted with checked countermodels, 25 of 30 first errors are located, and no correct trace is accused. But it proves only 468 of the 913 obligations of the 11 correct traces and certifies none: an error is usually a concrete falsehood that one counterexample exposes, while a step of an olympiad proof is whatever its author considered obvious, and its obligation can hide a lemma or a page of algebra.

Search is untrusted (\S\ref{sec:checking}), so a stronger prover changes nothing in what a verdict means, and we tried the simplest one. Claude Haiku~5.5 is given one open obligation at a time as a Lean theorem, selects its premises among those the calculus makes available to the step, and writes a proof; Lean checks it, and on failure its error message is returned, for at most four attempts. The model sees no label and nothing of the trace after the step. Of the 445 open obligations of the correct traces, Lean accepts proofs of 411, most at the first attempt and with a median length of six tactic lines. With them 879 of the 913 obligations (96\%) are proved, three traces have every obligation of their steps proved, and two receive a truth certificate; the first-error results are unchanged. Of the 34 obligations still open, ten are statements our export does not yet render in Lean, five involve a notion the program leaves uninterpreted, and three amount to a deep theorem or to the problem itself.

The gaps that informal proofs leave between consecutive sentences are thus real, and most are small enough for a small model to cross one at a time. What makes them crossable is the decomposition: the calculus turns a proof into obligations, each with its premises, where a checker of statements faces the final claim alone. 

\section{Related Work}
\label{sec:related}

\paragraph{Judging reasoning with models.} Process reward models score the steps of a trace~\cite{prm800k,mathshepherd} and general models judge it~\cite{zheng2023judge}; benchmarks for locating the first error~\cite{mrgsm8k,processbench,hard2verify} show how far such judges are from reliable~\cite{tyen2024mistakes,tracesurvey}. REVEAL annotates separately whether a step is attributable to evidence and whether it is logically correct~\cite{reveal}, a distinction close to ours between support and truth. A judge returns a score or an index; \oursys returns, for each step, an obligation and checked evidence.

\paragraph{Solvers in the loop.} Neurosymbolic methods~\cite{neurosymbolic} pair a model with a symbolic engine so that reasoning is \emph{produced} correctly. Logic-LM, LINC and SatLM have the model translate a problem into a logical or declarative specification and let a prover or SMT solver compute the answer~\cite{logiclm,linc,satlm}; certified deductive reasoning constrains a model's generation to steps a logical guide admits~\cite{logicguide}, and constrained decoding enforces semantic properties of generated programs~\cite{chopchop}. These systems solve a problem by a trusted route; we check the route a given text took, errors included.

\paragraph{Formal verification of reasoning steps.} Closest to our aim are systems that translate the steps of a trace into a formal language and check them. For mathematical problems, solutions are autoformalized and their steps checked in Isabelle, in Lean~4, or with computer algebra and SMT~\cite{dtv,safe,stepproof,mathvf}. For natural-language reasoning, Explanation-Refiner verifies and repairs explanations with a theorem prover~\cite{explanationrefiner}, and VeriCoT translates each step of a chain of thought into first-order logic, has a model supply premises from the context or from common sense, and uses an SMT solver to label a step grounded, ungrounded or contradictory~\cite{vericot}; MATP searches for a proof path through the steps~\cite{matp}. VeryTrace rewrites a trace in a language with explicit step dependencies, in the manner of entailment trees~\cite{entailmenttrees}, and checks it with deterministic tests and model audits~\cite{verytrace}, and FaithSieve extracts typed proof obligations from local units of an olympiad proof and accepts Lean evidence only for statements judged faithful to the text~\cite{faithsieve}.

We differ in three respects. These systems formalize \emph{steps}, each checked against premises that a pipeline or a model selects; \ourlang is a language for the \emph{trace}, with scopes, choices, exports and an answer, whose semantics determines the premises of every obligation. A wrong step is, in \ourlang, a well-formed action with a defined effect, withdrawal on a checked countermodel, and a stated consequence for everything after it (Corollary~\ref{cor:consistency}). And truth and support are separate obligations (Proposition~\ref{prop:answer}), with unstated knowledge entering as a library of named assumptions and not as premises generated per step.

\paragraph{Autoformalization, proving, and languages.} Autoformalization translates informal mathematics into a proof assistant~\cite{autoformalization,draftsketchprove}, and language models write whole proofs or drive proof search as agents~\cite{baldur,copra,leandojo,alphaproof}, with benchmarks and a research agenda for formal mathematical reasoning~\cite{putnambench,yang2025formal}. This work establishes \emph{statements}; it is the untrusted search for which the open obligations of \S\ref{sec:eval-h2v} wait, and it does not provide the obligation: a proof of the final claim by a prover's own route says nothing about the route the text took. \ourlang owes its frames to declarative proof languages~\cite{wenzel1999isar,naproche}, its evidence to the tradition of small checkers for untrusted search~\cite{lcf,pcc,drattrim}, and its insistence that an erroneous program still has a meaning, with its error localized, to typed holes~\cite{hazel,marked}.

\section{Limitations and Conclusion}
\label{sec:conclusion}

Three limits bound what we claim. \emph{The program is not the text}: every guarantee is about the program a model wrote, and two wrong traces of our evaluation have certificates because their programs do not render the error. \emph{Proof search}: on olympiad proofs our own search proves half of the obligations of correct traces, and a language model as prover brings this to 96\% in a single run that certifies two of eleven traces; the rest is open. \emph{The trusted base is not minimal}: the elaborator is trusted and not verified against the calculus, the theorems of \S\ref{sec:metatheory} are proved on paper, and arithmetic certificates are checked by their own checker and not by the kernel. 

A right answer can rest on wrong reasoning, and a true sentence on a reason that does not give it. We have argued that seeing this is a problem of semantics: a reasoning trace is a program, its steps act on a world of what is known so far, and a step is good when its claim stands in a precise relation to that world and to the reason it states. \ourlang makes the relation definite for traces that are wrong as well as for those that are right, withdraws what is refuted, and keeps what a domain knows in libraries whose assumptions are named. The verdicts are certificates where reasoning is elementary, and counterexamples with honest gaps where it is deep. Reasoning written by machines can be given what programs have long had: a language, a semantics, and evidence that does not ask to be believed.

\section*{AI Use}
\label{sec:aiuse}
Language models are components of \oursys in the roles the paper states: Claude Haiku~5.5 and Sonnet~5.5 wrote the programs (\S\ref{sec:writing}), models propose evidence that counts only when a checker accepts it (\S\ref{sec:checking}), and seven models serve as direct judges (\S\ref{sec:eval-judges}). AI assistants were used to help to write the code and polish this paper. 
\section*{Data-Availability Statement}
A copy of the artifact described here is submitted as supplementary material, and we will submit it to Artifact Evaluation. We will release as an artifact the elaborator of \ourlang with its library language, the two judges, the certificate checkers and the kernel, \ourlib, the 302 programs of the word-problem evaluation with their obligations, verdicts, certificates and countermodels, the Lean audit with its negative control, and the scripts that reproduce the numbers of \S\ref{sec:eval}, the ablations included. The word-problem run needs no input beyond the artifact. For the olympiad run we release the formal content of our programs, the obligations and the per-obligation verdicts; the programs quote the Hard2Verify solutions, which are available from their authors under their licence, and the run additionally needs an export of Mathlib, whose preparation the artifact documents.

\bibliographystyle{ACM-Reference-Format}
\bibliography{references}

%%% -*-BibTeX-*-
%%% Do NOT edit. File created by BibTeX with style
%%% ACM-Reference-Format-Journals [18-Jan-2012].

\begin{thebibliography}{53}

%%% ====================================================================
%%% NOTE TO THE USER: you can override these defaults by providing
%%% customized versions of any of these macros before the \bibliography
%%% command.  Each of them MUST provide its own final punctuation,
%%% except for \shownote{} and \showURL{}.  The latter does
%%% not use final punctuation, in order to avoid confusing it with
%%% the Web address.
%%%
%%% To suppress output of a particular field, define its macro to expand
%%% to an empty string, or better, \unskip, like this:
%%%
%%% \newcommand{\showURL}[1]{\unskip}   % LaTeX syntax
%%%
%%% \def \showURL #1{\unskip}           % plain TeX syntax
%%%
%%% ====================================================================

\ifx \showCODEN    \undefined \def \showCODEN     #1{\unskip}     \fi
\ifx \showISBNx    \undefined \def \showISBNx     #1{\unskip}     \fi
\ifx \showISBNxiii \undefined \def \showISBNxiii  #1{\unskip}     \fi
\ifx \showISSN     \undefined \def \showISSN      #1{\unskip}     \fi
\ifx \showLCCN     \undefined \def \showLCCN      #1{\unskip}     \fi
\ifx \shownote     \undefined \def \shownote      #1{#1}          \fi
\ifx \showarticletitle \undefined \def \showarticletitle #1{#1}   \fi
\ifx \showURL      \undefined \def \showURL       {\relax}        \fi
% The following commands are used for tagged output and should be
% invisible to TeX
\providecommand\bibfield[2]{#2}
\providecommand\bibinfo[2]{#2}
\providecommand\natexlab[1]{#1}
\providecommand\showeprint[2][]{arXiv:#2}
\makeatletter
\@ifundefined{NAT@parse@date}{}{\let\NAT@parse@date@orig\NAT@parse@date}
\@ifundefined{NAT@parse@date}{}{\def\NAT@parse@date#1#2#3#4#5#6@@{\NAT@parse@date@orig#1#2#3#4#5#6@@\def\NAT@tempyear{0000}\def\NAT@tempexlab{{?}}\ifx\NAT@year\NAT@tempyear\ifx\NAT@exlab\NAT@tempexlab\def\NAT@date{[n.\,d.]}\else\edef\NAT@date{[n.\,d.]\NAT@exlab}\fi\fi}}
\makeatother

\bibitem[{ammkrn}(2024)]%
        {nanoda}
\bibfield{author}{\bibinfo{person}{{ammkrn}}.} \bibinfo{year}{2024}\natexlab{}.
\newblock \bibinfo{title}{nanoda\_lib: A Type Checker for the {Lean}~4 Theorem
  Prover}.
\newblock \bibinfo{howpublished}{\url{https://github.com/ammkrn/nanoda_lib}}.
\newblock


\bibitem[Chaudhuri et~al\mbox{.}(2021)]%
        {neurosymbolic}
\bibfield{author}{\bibinfo{person}{Swarat Chaudhuri}, \bibinfo{person}{Kevin
  Ellis}, \bibinfo{person}{Oleksandr Polozov}, \bibinfo{person}{Rishabh Singh},
  \bibinfo{person}{Armando Solar-Lezama}, {and} \bibinfo{person}{Yisong Yue}.}
  \bibinfo{year}{2021}\natexlab{}.
\newblock \showarticletitle{Neurosymbolic Programming}.
\newblock \bibinfo{journal}{\emph{Foundations and Trends in Programming
  Languages}} \bibinfo{volume}{7}, \bibinfo{number}{3} (\bibinfo{year}{2021}),
  \bibinfo{pages}{158--243}.
\newblock


\bibitem[Cobbe et~al\mbox{.}(2021)]%
        {gsm8k}
\bibfield{author}{\bibinfo{person}{Karl Cobbe}, \bibinfo{person}{Vineet
  Kosaraju}, \bibinfo{person}{Mohammad Bavarian}, \bibinfo{person}{Mark Chen},
  \bibinfo{person}{Heewoo Jun}, \bibinfo{person}{Lukasz Kaiser},
  \bibinfo{person}{Matthias Plappert}, \bibinfo{person}{Jerry Tworek},
  \bibinfo{person}{Jacob Hilton}, \bibinfo{person}{Reiichiro Nakano},
  \bibinfo{person}{Christopher Hesse}, {and} \bibinfo{person}{John Schulman}.}
  \bibinfo{year}{2021}\natexlab{}.
\newblock \bibinfo{title}{Training Verifiers to Solve Math Word Problems}.
\newblock
\showeprint[arxiv]{2110.14168}


\bibitem[Dalvi et~al\mbox{.}(2021)]%
        {entailmenttrees}
\bibfield{author}{\bibinfo{person}{Bhavana Dalvi}, \bibinfo{person}{Peter
  Jansen}, \bibinfo{person}{Oyvind Tafjord}, \bibinfo{person}{Zhengnan Xie},
  \bibinfo{person}{Hannah Smith}, \bibinfo{person}{Leighanna Pipatanangkura},
  {and} \bibinfo{person}{Peter Clark}.} \bibinfo{year}{2021}\natexlab{}.
\newblock \showarticletitle{Explaining Answers with Entailment Trees}. In
  \bibinfo{booktitle}{\emph{EMNLP}}.
\newblock


\bibitem[De~Lon et~al\mbox{.}(2021)]%
        {naproche}
\bibfield{author}{\bibinfo{person}{Adrian De~Lon}, \bibinfo{person}{Peter
  Koepke}, \bibinfo{person}{Anton Lorenzen}, \bibinfo{person}{Adrian Marti},
  \bibinfo{person}{Marcel Sch{\"u}tz}, {and} \bibinfo{person}{Makarius
  Wenzel}.} \bibinfo{year}{2021}\natexlab{}.
\newblock \showarticletitle{The {Isabelle/Naproche} Natural Language Proof
  Assistant}. In \bibinfo{booktitle}{\emph{Automated Deduction -- CADE 28}}
  \emph{(\bibinfo{series}{LNCS}, Vol.~\bibinfo{volume}{12699})}.
  \bibinfo{pages}{614--624}.
\newblock
\href{https://doi.org/10.1007/978-3-030-79876-5_36}{doi:\nolinkurl{10.1007/978-3-030-79876-5_36}}


\bibitem[de~Moura and Ullrich(2021)]%
        {lean4}
\bibfield{author}{\bibinfo{person}{Leonardo de Moura} {and}
  \bibinfo{person}{Sebastian Ullrich}.} \bibinfo{year}{2021}\natexlab{}.
\newblock \showarticletitle{The Lean 4 Theorem Prover and Programming
  Language}. In \bibinfo{booktitle}{\emph{CADE}}.
\newblock


\bibitem[Feng et~al\mbox{.}(2026)]%
        {vericot}
\bibfield{author}{\bibinfo{person}{Yu Feng}, \bibinfo{person}{Nathaniel Weir},
  \bibinfo{person}{Kaj Bostrom}, \bibinfo{person}{Sam Bayless},
  \bibinfo{person}{Darion Cassel}, \bibinfo{person}{Sapana Chaudhary},
  \bibinfo{person}{Benjamin Kiesl-Reiter}, {and} \bibinfo{person}{Huzefa
  Rangwala}.} \bibinfo{year}{2026}\natexlab{}.
\newblock \showarticletitle{{VeriCoT}: Neuro-Symbolic Chain-of-Thought
  Validation via Logical Consistency Checks}. In
  \bibinfo{booktitle}{\emph{ICLR}}.
\newblock


\bibitem[First et~al\mbox{.}(2023)]%
        {baldur}
\bibfield{author}{\bibinfo{person}{Emily First}, \bibinfo{person}{Markus~N.
  Rabe}, \bibinfo{person}{Talia Ringer}, {and} \bibinfo{person}{Yuriy Brun}.}
  \bibinfo{year}{2023}\natexlab{}.
\newblock \showarticletitle{Baldur: Whole-Proof Generation and Repair with
  Large Language Models}. In \bibinfo{booktitle}{\emph{ESEC/FSE}}.
\newblock


\bibitem[{Google DeepMind}(2025)]%
        {geminiimo}
\bibfield{author}{\bibinfo{person}{{Google DeepMind}}.}
  \bibinfo{year}{2025}\natexlab{}.
\newblock \bibinfo{title}{Advanced Version of {Gemini} with {Deep Think}
  Officially Achieves Gold-Medal Standard at the {International Mathematical
  Olympiad}}.
\newblock
  \bibinfo{howpublished}{\url{https://deepmind.google/discover/blog/advanced-version-of-gemini-with-deep-think-officially-achieves-gold-medal-standard-at-the-international-mathematical-olympiad/}}.
\newblock


\bibitem[Gordon et~al\mbox{.}(1979)]%
        {lcf}
\bibfield{author}{\bibinfo{person}{Michael J.~C. Gordon},
  \bibinfo{person}{Robin Milner}, {and} \bibinfo{person}{Christopher~P.
  Wadsworth}.} \bibinfo{year}{1979}\natexlab{}.
\newblock \bibinfo{booktitle}{\emph{Edinburgh LCF: A Mechanised Logic of
  Computation}}.
\newblock \bibinfo{publisher}{Springer}.
\newblock


\bibitem[Guo et~al\mbox{.}(2025)]%
        {deepseekr1}
\bibfield{author}{\bibinfo{person}{Daya Guo} {et~al\mbox{.}}}
  \bibinfo{year}{2025}\natexlab{}.
\newblock \showarticletitle{DeepSeek-R1 Incentivizes Reasoning in LLMs through
  Reinforcement Learning}.
\newblock \bibinfo{journal}{\emph{Nature}}  \bibinfo{volume}{645}
  (\bibinfo{year}{2025}).
\newblock


\bibitem[Hoare(1969)]%
        {hoare}
\bibfield{author}{\bibinfo{person}{C.~A.~R. Hoare}.}
  \bibinfo{year}{1969}\natexlab{}.
\newblock \showarticletitle{An Axiomatic Basis for Computer Programming}.
\newblock \bibinfo{journal}{\emph{Commun. ACM}} \bibinfo{volume}{12},
  \bibinfo{number}{10} (\bibinfo{year}{1969}).
\newblock


\bibitem[Hu et~al\mbox{.}(2025)]%
        {stepproof}
\bibfield{author}{\bibinfo{person}{Xiaolin Hu}, \bibinfo{person}{Qinghua Zhou},
  \bibinfo{person}{Bogdan Grechuk}, {and} \bibinfo{person}{Ivan~Y. Tyukin}.}
  \bibinfo{year}{2025}\natexlab{}.
\newblock \bibinfo{title}{StepProof: Step-by-step verification of natural
  language mathematical proofs}.
\newblock
\showeprint[arxiv]{2506.10558}


\bibitem[Hubert et~al\mbox{.}(2025)]%
        {alphaproof}
\bibfield{author}{\bibinfo{person}{Thomas Hubert} {et~al\mbox{.}}}
  \bibinfo{year}{2025}\natexlab{}.
\newblock \showarticletitle{Olympiad-Level Formal Mathematical Reasoning with
  Reinforcement Learning}.
\newblock \bibinfo{journal}{\emph{Nature}} (\bibinfo{year}{2025}).
\newblock


\bibitem[Jacovi et~al\mbox{.}(2024)]%
        {reveal}
\bibfield{author}{\bibinfo{person}{Alon Jacovi}, \bibinfo{person}{Yonatan
  Bitton}, \bibinfo{person}{Bernd Bohnet}, \bibinfo{person}{Jonathan Herzig},
  \bibinfo{person}{Or Honovich}, \bibinfo{person}{Michael Tseng},
  \bibinfo{person}{Michael Collins}, \bibinfo{person}{Roee Aharoni}, {and}
  \bibinfo{person}{Mor Geva}.} \bibinfo{year}{2024}\natexlab{}.
\newblock \showarticletitle{A Chain-of-Thought Is as Strong as Its Weakest
  Link: A Benchmark for Verifiers of Reasoning Chains}. In
  \bibinfo{booktitle}{\emph{ACL (Long Papers)}}.
\newblock


\bibitem[Jiang et~al\mbox{.}(2023)]%
        {draftsketchprove}
\bibfield{author}{\bibinfo{person}{Albert~Q. Jiang} {et~al\mbox{.}}}
  \bibinfo{year}{2023}\natexlab{}.
\newblock \showarticletitle{Draft, Sketch, and Prove: Guiding Formal Theorem
  Provers with Informal Proofs}. In \bibinfo{booktitle}{\emph{ICLR}}.
\newblock


\bibitem[Lanham et~al\mbox{.}(2023)]%
        {lanham}
\bibfield{author}{\bibinfo{person}{Tamera Lanham} {et~al\mbox{.}}}
  \bibinfo{year}{2023}\natexlab{}.
\newblock \bibinfo{title}{Measuring Faithfulness in Chain-of-Thought
  Reasoning}.
\newblock
\showeprint[arxiv]{2307.13702}


\bibitem[Lee and Hockenmaier(2025)]%
        {tracesurvey}
\bibfield{author}{\bibinfo{person}{Jinu Lee} {and} \bibinfo{person}{Julia
  Hockenmaier}.} \bibinfo{year}{2025}\natexlab{}.
\newblock \showarticletitle{Evaluating Step-by-step Reasoning Traces: A
  Survey}. In \bibinfo{booktitle}{\emph{Findings of EMNLP}}.
  \bibinfo{pages}{1789--1814}.
\newblock


\bibitem[Leroy(2009)]%
        {compcert}
\bibfield{author}{\bibinfo{person}{Xavier Leroy}.}
  \bibinfo{year}{2009}\natexlab{}.
\newblock \showarticletitle{Formal Verification of a Realistic Compiler}.
\newblock \bibinfo{journal}{\emph{Commun. ACM}} \bibinfo{volume}{52},
  \bibinfo{number}{7} (\bibinfo{year}{2009}).
\newblock


\bibitem[Lightman et~al\mbox{.}(2024)]%
        {prm800k}
\bibfield{author}{\bibinfo{person}{Hunter Lightman}, \bibinfo{person}{Vineet
  Kosaraju}, \bibinfo{person}{Yura Burda}, \bibinfo{person}{Harri Edwards},
  \bibinfo{person}{Bowen Baker}, \bibinfo{person}{Teddy Lee},
  \bibinfo{person}{Jan Leike}, \bibinfo{person}{John Schulman},
  \bibinfo{person}{Ilya Sutskever}, {and} \bibinfo{person}{Karl Cobbe}.}
  \bibinfo{year}{2024}\natexlab{}.
\newblock \showarticletitle{Let's Verify Step by Step}. In
  \bibinfo{booktitle}{\emph{ICLR}}.
\newblock


\bibitem[Liu et~al\mbox{.}(2025)]%
        {safe}
\bibfield{author}{\bibinfo{person}{Chengwu Liu} {et~al\mbox{.}}}
  \bibinfo{year}{2025}\natexlab{}.
\newblock \showarticletitle{Safe: Enhancing Mathematical Reasoning in Large
  Language Models via Retrospective Step-aware Formal Verification}. In
  \bibinfo{booktitle}{\emph{ACL (Long Papers)}}. \bibinfo{pages}{12171--12186}.
\newblock
\href{https://doi.org/10.18653/v1/2025.acl-long.594}{doi:\nolinkurl{10.18653/v1/2025.acl-long.594}}


\bibitem[Lu et~al\mbox{.}(2024)]%
        {lu2024aiscientist}
\bibfield{author}{\bibinfo{person}{Chris Lu}, \bibinfo{person}{Cong Lu},
  \bibinfo{person}{Robert~Tjarko Lange}, \bibinfo{person}{Jakob Foerster},
  \bibinfo{person}{Jeff Clune}, {and} \bibinfo{person}{David Ha}.}
  \bibinfo{year}{2024}\natexlab{}.
\newblock \bibinfo{title}{The {AI} Scientist: Towards Fully Automated
  Open-Ended Scientific Discovery}.
\newblock
\showeprint[arxiv]{2408.06292}


\bibitem[Nagy et~al\mbox{.}(2026)]%
        {chopchop}
\bibfield{author}{\bibinfo{person}{Shaan Nagy}, \bibinfo{person}{Timothy Zhou},
  \bibinfo{person}{Nadia Polikarpova}, {and} \bibinfo{person}{Loris D'Antoni}.}
  \bibinfo{year}{2026}\natexlab{}.
\newblock \showarticletitle{{ChopChop}: A Programmable Framework for
  Semantically Constraining the Output of Language Models}.
\newblock \bibinfo{journal}{\emph{Proc. ACM Program. Lang.}}
  \bibinfo{volume}{10}, \bibinfo{number}{POPL} (\bibinfo{year}{2026}).
\newblock


\bibitem[Necula(1997)]%
        {pcc}
\bibfield{author}{\bibinfo{person}{George~C. Necula}.}
  \bibinfo{year}{1997}\natexlab{}.
\newblock \showarticletitle{Proof-Carrying Code}. In
  \bibinfo{booktitle}{\emph{POPL}}.
\newblock


\bibitem[Olausson et~al\mbox{.}(2023)]%
        {linc}
\bibfield{author}{\bibinfo{person}{Theo~X. Olausson}, \bibinfo{person}{Alex
  Gu}, \bibinfo{person}{Benjamin Lipkin}, \bibinfo{person}{Cedegao~E. Zhang},
  \bibinfo{person}{Armando Solar-Lezama}, \bibinfo{person}{Joshua~B.
  Tenenbaum}, {and} \bibinfo{person}{Roger Levy}.}
  \bibinfo{year}{2023}\natexlab{}.
\newblock \showarticletitle{{LINC}: A Neurosymbolic Approach for Logical
  Reasoning by Combining Language Models with First-Order Logic Provers}. In
  \bibinfo{booktitle}{\emph{EMNLP}}.
\newblock


\bibitem[Omar et~al\mbox{.}(2019)]%
        {hazel}
\bibfield{author}{\bibinfo{person}{Cyrus Omar}, \bibinfo{person}{Ian Voysey},
  \bibinfo{person}{Ravi Chugh}, {and} \bibinfo{person}{Matthew~A. Hammer}.}
  \bibinfo{year}{2019}\natexlab{}.
\newblock \showarticletitle{Live Functional Programming with Typed Holes}. In
  \bibinfo{booktitle}{\emph{POPL}}.
\newblock


\bibitem[Pan et~al\mbox{.}(2023)]%
        {logiclm}
\bibfield{author}{\bibinfo{person}{Liangming Pan}, \bibinfo{person}{Alon
  Albalak}, \bibinfo{person}{Xinyi Wang}, {and} \bibinfo{person}{William~Yang
  Wang}.} \bibinfo{year}{2023}\natexlab{}.
\newblock \showarticletitle{Logic-{LM}: Empowering Large Language Models with
  Symbolic Solvers for Faithful Logical Reasoning}. In
  \bibinfo{booktitle}{\emph{Findings of EMNLP}}.
\newblock


\bibitem[Pandit et~al\mbox{.}(2026)]%
        {hard2verify}
\bibfield{author}{\bibinfo{person}{Shrey Pandit} {et~al\mbox{.}}}
  \bibinfo{year}{2026}\natexlab{}.
\newblock \showarticletitle{{Hard2Verify}: A Step-Level Verification Benchmark
  for Open-Ended Frontier Math}. In \bibinfo{booktitle}{\emph{ACL (Long
  Papers)}}.
\newblock
\newblock
\shownote{arXiv:2510.13744}.


\bibitem[Petrov et~al\mbox{.}(2025)]%
        {petrov2025proof}
\bibfield{author}{\bibinfo{person}{Ivo Petrov}, \bibinfo{person}{Jasper
  Dekoninck}, \bibinfo{person}{Lyuboslav Baltadzhiev}, \bibinfo{person}{Maria
  Drencheva}, \bibinfo{person}{Kristian Minchev}, \bibinfo{person}{Mislav
  Balunovi{\'c}}, \bibinfo{person}{Nikola Jovanovi{\'c}}, {and}
  \bibinfo{person}{Martin Vechev}.} \bibinfo{year}{2025}\natexlab{}.
\newblock \bibinfo{title}{Proof or Bluff? Evaluating {LLMs} on 2025 {USA} Math
  Olympiad}.
\newblock
\showeprint[arxiv]{2503.21934}


\bibitem[Poesia et~al\mbox{.}(2024)]%
        {logicguide}
\bibfield{author}{\bibinfo{person}{Gabriel Poesia}, \bibinfo{person}{Kanishk
  Gandhi}, \bibinfo{person}{Eric Zelikman}, {and} \bibinfo{person}{Noah~D.
  Goodman}.} \bibinfo{year}{2024}\natexlab{}.
\newblock \showarticletitle{Certified Deductive Reasoning with Language
  Models}.
\newblock \bibinfo{journal}{\emph{Transactions on Machine Learning Research}}
  (\bibinfo{year}{2024}).
\newblock


\bibitem[Quan et~al\mbox{.}(2024)]%
        {explanationrefiner}
\bibfield{author}{\bibinfo{person}{Xin Quan}, \bibinfo{person}{Marco
  Valentino}, \bibinfo{person}{Louise~A. Dennis}, {and}
  \bibinfo{person}{Andr{\'e} Freitas}.} \bibinfo{year}{2024}\natexlab{}.
\newblock \showarticletitle{Verification and Refinement of Natural Language
  Explanations through {LLM}-Symbolic Theorem Proving}. In
  \bibinfo{booktitle}{\emph{EMNLP}}. \bibinfo{pages}{2933--2958}.
\newblock


\bibitem[Thakur et~al\mbox{.}(2024)]%
        {copra}
\bibfield{author}{\bibinfo{person}{Amitayush Thakur}, \bibinfo{person}{George
  Tsoukalas}, \bibinfo{person}{Yeming Wen}, \bibinfo{person}{Jimmy Xin}, {and}
  \bibinfo{person}{Swarat Chaudhuri}.} \bibinfo{year}{2024}\natexlab{}.
\newblock \showarticletitle{An In-Context Learning Agent for Formal
  Theorem-Proving}. In \bibinfo{booktitle}{\emph{Conference on Language
  Modeling (COLM)}}.
\newblock


\bibitem[{The mathlib Community}(2020)]%
        {mathlib}
\bibfield{author}{\bibinfo{person}{{The mathlib Community}}.}
  \bibinfo{year}{2020}\natexlab{}.
\newblock \showarticletitle{The Lean Mathematical Library}. In
  \bibinfo{booktitle}{\emph{CPP}}.
\newblock


\bibitem[Tsoukalas et~al\mbox{.}(2024)]%
        {putnambench}
\bibfield{author}{\bibinfo{person}{George Tsoukalas}, \bibinfo{person}{Jasper
  Lee}, \bibinfo{person}{John Jennings}, \bibinfo{person}{Jimmy Xin},
  \bibinfo{person}{Michelle Ding}, \bibinfo{person}{Michael Jennings},
  \bibinfo{person}{Amitayush Thakur}, {and} \bibinfo{person}{Swarat
  Chaudhuri}.} \bibinfo{year}{2024}\natexlab{}.
\newblock \showarticletitle{{PutnamBench}: Evaluating Neural Theorem-Provers on
  the {Putnam} Mathematical Competition}. In \bibinfo{booktitle}{\emph{NeurIPS
  Datasets and Benchmarks}}.
\newblock


\bibitem[Turpin et~al\mbox{.}(2023)]%
        {turpin}
\bibfield{author}{\bibinfo{person}{Miles Turpin}, \bibinfo{person}{Julian
  Michael}, \bibinfo{person}{Ethan Perez}, {and} \bibinfo{person}{Samuel~R.
  Bowman}.} \bibinfo{year}{2023}\natexlab{}.
\newblock \showarticletitle{Language Models Don't Always Say What They Think:
  Unfaithful Explanations in Chain-of-Thought Prompting}. In
  \bibinfo{booktitle}{\emph{NeurIPS}}.
\newblock


\bibitem[Tyen et~al\mbox{.}(2024)]%
        {tyen2024mistakes}
\bibfield{author}{\bibinfo{person}{Gladys Tyen}, \bibinfo{person}{Hassan
  Mansoor}, \bibinfo{person}{Victor C{\u{a}}rbune}, \bibinfo{person}{Peter
  Chen}, {and} \bibinfo{person}{Tony Mak}.} \bibinfo{year}{2024}\natexlab{}.
\newblock \showarticletitle{{LLMs} Cannot Find Reasoning Errors, but Can
  Correct Them Given the Error Location}. In \bibinfo{booktitle}{\emph{Findings
  of ACL}}. \bibinfo{pages}{13894--13908}.
\newblock


\bibitem[Wang et~al\mbox{.}(2024)]%
        {mathshepherd}
\bibfield{author}{\bibinfo{person}{Peiyi Wang}, \bibinfo{person}{Lei Li},
  \bibinfo{person}{Zhihong Shao}, \bibinfo{person}{R.~X. Xu},
  \bibinfo{person}{Damai Dai}, \bibinfo{person}{Yifei Li},
  \bibinfo{person}{Deli Chen}, \bibinfo{person}{Yu Wu}, {and}
  \bibinfo{person}{Zhifang Sui}.} \bibinfo{year}{2024}\natexlab{}.
\newblock \showarticletitle{Math-Shepherd: Verify and Reinforce {LLMs}
  Step-by-step without Human Annotations}. In \bibinfo{booktitle}{\emph{ACL
  (Long Papers)}}.
\newblock


\bibitem[Wang et~al\mbox{.}(2026)]%
        {faithsieve}
\bibfield{author}{\bibinfo{person}{Ziyu Wang}, \bibinfo{person}{Qiming Dai},
  \bibinfo{person}{Yishan Wu}, {and} \bibinfo{person}{Zaiwen Wen}.}
  \bibinfo{year}{2026}\natexlab{}.
\newblock \bibinfo{title}{{FaithSieve}: Fine-Grained Evaluation of Math Proofs
  with Faithful Formal Evidence}.
\newblock
\showeprint[arxiv]{2608.26310}


\bibitem[Wei et~al\mbox{.}(2022)]%
        {cot}
\bibfield{author}{\bibinfo{person}{Jason Wei}, \bibinfo{person}{Xuezhi Wang},
  \bibinfo{person}{Dale Schuurmans}, \bibinfo{person}{Maarten Bosma},
  \bibinfo{person}{Brian Ichter}, \bibinfo{person}{Fei Xia},
  \bibinfo{person}{Ed~H. Chi}, \bibinfo{person}{Quoc~V. Le}, {and}
  \bibinfo{person}{Denny Zhou}.} \bibinfo{year}{2022}\natexlab{}.
\newblock \showarticletitle{Chain-of-Thought Prompting Elicits Reasoning in
  Large Language Models}. In \bibinfo{booktitle}{\emph{NeurIPS}}.
\newblock


\bibitem[Wenzel(1999)]%
        {wenzel1999isar}
\bibfield{author}{\bibinfo{person}{Markus Wenzel}.}
  \bibinfo{year}{1999}\natexlab{}.
\newblock \showarticletitle{Isar---A Generic Interpretative Approach to
  Readable Formal Proof Documents}. In \bibinfo{booktitle}{\emph{TPHOLs}}
  \emph{(\bibinfo{series}{LNCS}, Vol.~\bibinfo{volume}{1690})}.
\newblock


\bibitem[Wetzler et~al\mbox{.}(2014)]%
        {drattrim}
\bibfield{author}{\bibinfo{person}{Nathan Wetzler}, \bibinfo{person}{Marijn
  J.~H. Heule}, {and} \bibinfo{person}{Warren~A. Hunt, Jr.}}
  \bibinfo{year}{2014}\natexlab{}.
\newblock \showarticletitle{{DRAT-trim}: Efficient Checking and Trimming Using
  Expressive Clausal Proofs}. In \bibinfo{booktitle}{\emph{Theory and
  Applications of Satisfiability Testing -- SAT 2014}}
  \emph{(\bibinfo{series}{LNCS}, Vol.~\bibinfo{volume}{8561})}.
  \bibinfo{pages}{422--429}.
\newblock


\bibitem[Wu et~al\mbox{.}(2022)]%
        {autoformalization}
\bibfield{author}{\bibinfo{person}{Yuhuai Wu}, \bibinfo{person}{Albert~Q.
  Jiang}, \bibinfo{person}{Wenda Li}, \bibinfo{person}{Markus~N. Rabe},
  \bibinfo{person}{Charles Staats}, \bibinfo{person}{Mateja Jamnik}, {and}
  \bibinfo{person}{Christian Szegedy}.} \bibinfo{year}{2022}\natexlab{}.
\newblock \showarticletitle{Autoformalization with Large Language Models}. In
  \bibinfo{booktitle}{\emph{NeurIPS}}.
\newblock


\bibitem[Yang et~al\mbox{.}(2023)]%
        {leandojo}
\bibfield{author}{\bibinfo{person}{Kaiyu Yang} {et~al\mbox{.}}}
  \bibinfo{year}{2023}\natexlab{}.
\newblock \showarticletitle{{LeanDojo}: Theorem Proving with
  Retrieval-Augmented Language Models}. In \bibinfo{booktitle}{\emph{NeurIPS
  Datasets and Benchmarks}}.
\newblock


\bibitem[Yang et~al\mbox{.}(2025)]%
        {yang2025formal}
\bibfield{author}{\bibinfo{person}{Kaiyu Yang}, \bibinfo{person}{Gabriel
  Poesia}, \bibinfo{person}{Jingxuan He}, \bibinfo{person}{Wenda Li},
  \bibinfo{person}{Kristin Lauter}, \bibinfo{person}{Swarat Chaudhuri}, {and}
  \bibinfo{person}{Dawn Song}.} \bibinfo{year}{2025}\natexlab{}.
\newblock \showarticletitle{Position: Formal Mathematical Reasoning---A New
  Frontier in {AI}}. In \bibinfo{booktitle}{\emph{ICML}}.
\newblock


\bibitem[Ye et~al\mbox{.}(2023)]%
        {satlm}
\bibfield{author}{\bibinfo{person}{Xi Ye}, \bibinfo{person}{Qiaochu Chen},
  \bibinfo{person}{Isil Dillig}, {and} \bibinfo{person}{Greg Durrett}.}
  \bibinfo{year}{2023}\natexlab{}.
\newblock \showarticletitle{{SatLM}: Satisfiability-Aided Language Models Using
  Declarative Prompting}. In \bibinfo{booktitle}{\emph{NeurIPS}}.
\newblock


\bibitem[Zeng et~al\mbox{.}(2023)]%
        {mrgsm8k}
\bibfield{author}{\bibinfo{person}{Zhongshen Zeng}, \bibinfo{person}{Pengguang
  Chen}, \bibinfo{person}{Shu Liu}, \bibinfo{person}{Haiyun Jiang}, {and}
  \bibinfo{person}{Jiaya Jia}.} \bibinfo{year}{2023}\natexlab{}.
\newblock \bibinfo{title}{{MR-GSM8K}: A Meta-Reasoning Benchmark for Large
  Language Model Evaluation}.
\newblock
\showeprint[arxiv]{2312.17080}


\bibitem[Zhao et~al\mbox{.}(2024)]%
        {marked}
\bibfield{author}{\bibinfo{person}{Eric Zhao}, \bibinfo{person}{Raef Maroof},
  \bibinfo{person}{Anand Dukkipati}, \bibinfo{person}{Andrew Blinn},
  \bibinfo{person}{Zhiyi Pan}, {and} \bibinfo{person}{Cyrus Omar}.}
  \bibinfo{year}{2024}\natexlab{}.
\newblock \showarticletitle{Total Type Error Localization and Recovery with
  Holes}.
\newblock \bibinfo{journal}{\emph{Proc. ACM Program. Lang.}}
  \bibinfo{volume}{8}, \bibinfo{number}{POPL} (\bibinfo{year}{2024}).
\newblock
\href{https://doi.org/10.1145/3632910}{doi:\nolinkurl{10.1145/3632910}}


\bibitem[Zheng et~al\mbox{.}(2025b)]%
        {processbench}
\bibfield{author}{\bibinfo{person}{Chujie Zheng}, \bibinfo{person}{Zhenru
  Zhang}, \bibinfo{person}{Beichen Zhang}, \bibinfo{person}{Runji Lin},
  \bibinfo{person}{Keming Lu}, \bibinfo{person}{Bowen Yu},
  \bibinfo{person}{Dayiheng Liu}, \bibinfo{person}{Jingren Zhou}, {and}
  \bibinfo{person}{Junyang Lin}.} \bibinfo{year}{2025}\natexlab{b}.
\newblock \showarticletitle{ProcessBench: Identifying Process Errors in
  Mathematical Reasoning}. In \bibinfo{booktitle}{\emph{ACL}}.
\newblock
\newblock
\shownote{arXiv:2412.06559}.


\bibitem[Zheng et~al\mbox{.}(2023)]%
        {zheng2023judge}
\bibfield{author}{\bibinfo{person}{Lianmin Zheng} {et~al\mbox{.}}}
  \bibinfo{year}{2023}\natexlab{}.
\newblock \showarticletitle{Judging {LLM}-as-a-Judge with {MT-Bench} and
  {Chatbot Arena}}. In \bibinfo{booktitle}{\emph{NeurIPS Datasets and
  Benchmarks}}.
\newblock


\bibitem[Zheng et~al\mbox{.}(2025a)]%
        {matp}
\bibfield{author}{\bibinfo{person}{Xinyi Zheng}, \bibinfo{person}{Ningke Li},
  \bibinfo{person}{Xiaokun Luan}, \bibinfo{person}{Kailong Wang},
  \bibinfo{person}{Ling Shi}, \bibinfo{person}{Meng Sun}, {and}
  \bibinfo{person}{Haoyu Wang}.} \bibinfo{year}{2025}\natexlab{a}.
\newblock \bibinfo{title}{Beyond Correctness: Exposing {LLM}-generated Logical
  Flaws in Reasoning via Multi-step Automated Theorem Proving}.
\newblock
\showeprint[arxiv]{2512.23511}


\bibitem[Zhong et~al\mbox{.}(2026)]%
        {verytrace}
\bibfield{author}{\bibinfo{person}{Ninghan Zhong}, \bibinfo{person}{Ahmet~Ege
  Tanriverdi}, \bibinfo{person}{Kaan Kale}, {and} \bibinfo{person}{Sriram
  Vishwanath}.} \bibinfo{year}{2026}\natexlab{}.
\newblock \bibinfo{title}{{VeryTrace}: Verifying Reasoning Traces through
  Compilable Formalism and Structured Verification}.
\newblock
\showeprint[arxiv]{2606.24124}


\bibitem[Zhou et~al\mbox{.}(2024)]%
        {dtv}
\bibfield{author}{\bibinfo{person}{Jin~Peng Zhou}, \bibinfo{person}{Charles
  Staats}, \bibinfo{person}{Wenda Li}, \bibinfo{person}{Christian Szegedy},
  \bibinfo{person}{Kilian~Q. Weinberger}, {and} \bibinfo{person}{Yuhuai Wu}.}
  \bibinfo{year}{2024}\natexlab{}.
\newblock \showarticletitle{Don't Trust: Verify -- Grounding LLM Quantitative
  Reasoning with Autoformalization}. In \bibinfo{booktitle}{\emph{ICLR}}.
\newblock


\bibitem[Zhou and Zhang(2025)]%
        {mathvf}
\bibfield{author}{\bibinfo{person}{Kuo Zhou} {and} \bibinfo{person}{Lu Zhang}.}
  \bibinfo{year}{2025}\natexlab{}.
\newblock \bibinfo{title}{Step-Wise Formal Verification for {LLM}-Based
  Mathematical Problem Solving}.
\newblock
\showeprint[arxiv]{2505.20869}


\end{thebibliography}

\appendix

\section{Surface Forms}
\label{app:sugar}

The surface language of \ourlang has forms that the core of \S\ref{sec:calculus} does not. Each is defined by translation into the core before any rule applies, so the rules, and the theorems of \S\ref{sec:metatheory}, cover programs that use them. Table~\ref{tab:sugar} lists the forms. In the table $T$ is the thesis of the enclosing frame, and $\uparrow$ is the \emph{preceding unit}: the claims of the line before in the same frame, or the export of a frame that has just closed.

\begin{table}[h]
\caption{Surface forms of \ourlang and their translation into the core.}
\label{tab:sugar}
\small
\begin{tabular}{@{}>{\raggedright\arraybackslash}p{.33\linewidth}>{\raggedright\arraybackslash}p{.63\linewidth}@{}}
\toprule
surface form & core \\
\midrule
$\kw{so}\ p$ & $\kw{since}\ {\uparrow}\kw{,}\ p$ \\
$R\ t_0\,\rho_1\,t_1\cdots\rho_k\,t_k$ \ (a chain) & one claim per link: $R\ t_0\rho_1t_1$, then $t_{i-1}\rho_it_i$ with the basis $B$ and the link before it; the composite $t_0\,\rho\,t_k$ joins the world with the links and is withdrawn if one of them is \\
$\kw{since}\ r\kw{,}\ p$ with $r$ a proposition & $r$ as a claim of its own (\textsc{Law} if it is closed and universal), then $p$ with the label of $r$ in its basis \\
$R\ \kw{contradiction}$ & $R\ \mathsf{False}$; inside a \kw{suppose} frame it also closes the frame \\
$\kw{only}\ p$ & $p$; in a frame $\kw{for}\ x\in\kw{asked}$ it makes $p$ the thesis of the frame, so that the export states that every member satisfies $p$ \\
$\kw{cases:}$ \ or a first $\kw{case}\ H\kw{:}$ & $\kw{split}\ H_1\mid\cdots\mid H_n$ over the conditions of the cases that follow \\
$\kw{otherwise:}$ & $\kw{case}\ \neg H_1\wedge\cdots\wedge\neg H_k$ for the cases before it \\
$\kw{induction}\ n\ge b\kw{,\ claim}\ P\,n\kw{:}$ \ $\kw{base:}\ b_0$ \ $\kw{step}\ n\kw{:}\ b_1$ \ \kw{end} & a frame $\kw{claim}\ P\,b\kw{:}\ b_0$; a frame $\kw{for}\ n\ \kw{with}\ b\le n\kw{,\ assume}\ P\,n\kw{,\ claim}\ P(n{+}1)\kw{:}\ b_1$; then $\forall n\ge b.\ P\,n$ joins, by the induction theorem of the library applied to the two exports \\
$\kw{wlog}\ H\ \kw{swap}\ a\ b\kw{:}\ b'$ & a claim $H\vee H[a{\leftrightarrow}b]$; a claim that the hypotheses on $a,b$ and the thesis $T$ are symmetric in $a,b$; a frame $\kw{assume}\ H\kw{,\ claim}\ T\kw{:}\ b'$; then $T$ joins \\
$R\ \kw{suffices}\ P$ & $R\ (P\to T)$; the thesis of the enclosing frame becomes $P$ \\
$R\ \kw{similarly}\ \ell\ \kw{with}\ x:=t\kw{,}\ p$ & for $\ell$ a frame exporting $\forall x.\,H\to q$: a claim of $H[t/x]$, then $p$ with basis $\ell$ and that claim \\
$\kw{since}\ [N]\ \kw{at}\ \vec t\kw{,}\ p$ \ ($N$ a library theorem) & one claim per hypothesis of $N$ at $\vec t$, then $p$ with the conclusion of $N$ at $\vec t$ as its reason \\
$\kw{ask}\ x:T:=t$ & a goal whose asked quantity is a name for $t$; the answer $v$ is the claim $t=v$ \\
$\kw{given}\ o:K(\vec t)$,\ \ $\kw{event}\ e\ @n:P\ \vec t$ & the quantities of $o$ and the instances of the library at $o$ and at the event (\S\ref{sec:lib-elab}) \\
$\kw{likely}\ p$,\ \ $\kw{remark}\ \ldots$ & a claim of $p$ marked as tentative;\ \ nothing: the sentence asserts nothing \\
\bottomrule
\end{tabular}
\end{table}

Line-initial words of the text are accepted as synonyms of the keywords (\emph{hence}, \emph{thus}, \emph{therefore} for \kw{so}; \emph{because}, \emph{as}, \emph{by} for \kw{since}; \emph{let}, \emph{define} for \kw{let}; \emph{choose}, \emph{pick}, \emph{there exists} for \kw{obtain}; \emph{if}, \emph{when} for \kw{assume}), which lets a program stay close to the wording of its trace.

\section{Proofs}
\label{app:proofs}

We prove the statements of \S\ref{sec:metatheory}. The proofs are elementary inductions on the run. They are given on paper; a Lean development of the soundness theorem exists for an earlier form of the calculus, in which a claim was withdrawn when the knowledge entails its negation, and has not been ported to the rules of \S\ref{sec:rules}.

\paragraph{Setting.} A valuation assigns a value to every object in scope: the objects of the knowledge, the variables of the open frames, and the objects chosen or named by the entries. We write $v\models\Gamma$ when $v$ satisfies every proposition of $\Gamma$, and $\Gamma\models p$ when every such $v$ satisfies $p$. For a world $W=f_m::\cdots::f_1::\langle\Sigma\mid E_0\rangle$ with $f_i=\langle\vec x_i.\,H_i\mid E_i\rangle$, let $D_i$ be the list of the properties $h$ of the object entries $(\vec y,h)$ and of the equations $x=t$ of the name entries in $E_0,\ldots,E_i$, in the order in which they were made. The visible list is $V(W)=\Sigma,H_1,\ldots,H_m,E_0,\ldots,E_m$, an object entry contributing its property and a name entry its equation.

A run is \emph{decided} when $\rho$ is sound and every truth obligation it has owed is valid or belongs to $\rho$. A decided run contains no \kw{opaque} entry, whose obligation is neither.

\begin{lemma}[Invariant]
\label{lem:invariant}
Let $W$ be a world reached by a decided run. For every $i\le m$:
\begin{enumerate}
\item[(a)] for every claim entry $p$ of $E_i$: \ $\Sigma,H_1,\ldots,H_i,D_i\models p$;
\item[(b)] for every object entry $(\vec y,h)$ of $E_i$, with $D'$ the part of $D_i$ made before it: \ $\Sigma,H_1,\ldots,H_i,D'\models\exists\vec y.\,h$; and for every name entry $x:=t$, $x$ does not occur in $t$ or in any earlier entry.
\end{enumerate}
\end{lemma}

\begin{proof}
By induction on the length of the run. The initial world $\langle\Sigma\mid\epsilon\rangle$ has no entries. For the step, let $W$ satisfy (a) and (b) and consider the rule applied. From (a) for all frames, every claim entry of $W$ is entailed by $\Sigma,C(W),D_m$, hence
\[
\Sigma,C(W),D_m\models q\quad\text{for every }q\in V(W).\tag{$*$}
\]

\textsc{Claim}, \textsc{Claim-R}. If the truth obligation $V(W)\models p$ is in $\rho$, the world is unchanged. Otherwise it is valid, since the run is decided, and by $(*)$ and cut $\Sigma,C(W),D_m\models p$, which is (a) for the new entry of the top frame.

\textsc{Law}. If the obligation is not in $\rho$ it is valid: $\mathcal B\models p$, and $\mathcal B\subseteq\Sigma$.

\textsc{Obtain}. If not refuted, $V(W)\models\exists\vec y.\,h$ is valid, and by $(*)$ $\Sigma,C(W),D_m\models\exists\vec y.\,h$; this is (b), with $D'=D_m$, since $\vec y$ is fresh. A name $x:=t$ has $x$ fresh.

\textsc{Open}. The new frame has no entries, and the other frames are unchanged.

\textsc{Split}, \textsc{Answer}. The world is unchanged.

\textsc{Close}. Let $f=\langle\vec x.\,H\mid E\rangle_\kappa$ be the top frame and $W$ the world below it, with conditions $H_1,\ldots,H_{m-1}$. If the obligation $V(f::W)\models q$ for the thesis $q$ is in $\rho$, the export is not added. Otherwise it is valid, or $q$ is the last claim of $E$ and no obligation is owed; in both cases, by $(*)$ for $f::W$,
\[
\Sigma,H_1,\ldots,H_{m-1},H,D_m\models q.\tag{$**$}
\]
Let $v\models\Sigma,H_1,\ldots,H_{m-1},D_{m-1}$, with any values for $\vec x$ such that $v\models H$. The objects chosen or named in $E$ are $\vec y_1,\ldots,\vec y_k$ in order, with properties $h_1,\ldots,h_k$. By (b) for $f$, applied $k$ times, $v$ extends to values for $\vec y_1,\ldots,\vec y_k$ that satisfy $h_1,\ldots,h_k$: each $\exists\vec y_j.\,h_j$ is entailed by the premises already satisfied, and a named object takes the value of its term. The extension $v'$ satisfies $\Sigma,H_1,\ldots,H_{m-1},H,D_m$, so by $(**)$ $v'\models q$.

If $\kappa$ is the kind of \kw{assume}, \kw{for} or \kw{case}, the export is $\forall\vec x.\ H\to\exists\vec y.\,(\vec h\wedge q)$, with $\vec y$ among the $\vec y_j$ and $\vec h$ their properties. The values of $v'$ witness the existential, and $\vec x$ and the choice of $v$ were arbitrary, so $\Sigma,H_1,\ldots,H_{m-1},D_{m-1}\models\mathrm{export}(f)$: (a) for the new entry of the frame below.

If $\kappa$ is the kind of \kw{suppose}, the thesis is $\mathsf{False}$ and the export is $\neg H$. If some $v\models\Sigma,H_1,\ldots,H_{m-1},D_{m-1}$ satisfied $H$, the extension $v'$ above would satisfy $\mathsf{False}$. So $\Sigma,H_1,\ldots,H_{m-1},D_{m-1}\models\neg H$.
\end{proof}

\begin{lemma}[Chosen objects can be discharged]
\label{lem:discharge}
In a world reached by a decided run, if $\Sigma,H_1,\ldots,H_i,D_i\models p$ and no object chosen or named in $E_0,\ldots,E_i$ occurs in $p$, then $\Sigma,H_1,\ldots,H_i\models p$.
\end{lemma}

\begin{proof}
A valuation of $\Sigma,H_1,\ldots,H_i$ extends, by part (b) of Lemma~\ref{lem:invariant} applied to the object entries in order, to one that satisfies $D_i$ as well; the extension satisfies $p$, and it agrees with the original on the objects of $p$.
\end{proof}

\paragraph{Theorem~\ref{thm:soundness} (Soundness).} This is part (a) of Lemma~\ref{lem:invariant} with part (b) and Lemma~\ref{lem:discharge}: every claim entry of frame $f_i$ follows from $\Sigma$, the conditions $H_1,\ldots,H_i$ and the properties of the objects chosen before it, each of which exists; and a claim that mentions no chosen object follows from $\Sigma,H_1,\ldots,H_i$ alone. Exports mention no object of the frame they leave, by construction.

\paragraph{Corollary~\ref{cor:truth} (Truth certificate).} With a truth certificate every truth obligation is valid, so the run is decided with $\rho=\emptyset$ and no claim is withdrawn; Theorem~\ref{thm:soundness} applies to every claim. The truth obligations of \textsc{Answer}, owed in the bottom frame, give $\Sigma,D_0\models\kw{asked}=S$ by $(*)$, and $\Sigma\models\kw{asked}=S$ by Lemma~\ref{lem:discharge} when the answer mentions no chosen object.

\paragraph{Corollary~\ref{cor:consistency} (Consistency).} $\Sigma,C(W)\subseteq V(W)$ gives one direction. For the other, let $v\models\Sigma,C(W)$. As in the proof of Lemma~\ref{lem:discharge}, $v$ extends to $v'\models D_m$, and by $(*)$ $v'$ satisfies every proposition of $V(W)$.

\paragraph{Theorem~\ref{thm:support} (Support).} Assume a full certificate. For an entry $\ell$ with a basis, the support obligation $B(W_\ell),A_\ell\models p_\ell$ is valid, where $W_\ell$ is the world at $\ell$ and $A_\ell$ the propositions of the entries it cites; none is withdrawn, since the certificate is in particular a truth certificate. This is the first claim. An entry is cited only from a line after it, so the citation relation is well founded. Call an entry a \emph{source} if it has no basis: a claim stated without a reason, a cited proposition, an export. We show by induction on the position of $\ell$ that $p_\ell$ is entailed by $B(W_\ell)$ together with the sources from which $\ell$ is reachable. If $\ell$ is a source there is nothing to show. Otherwise each cited $\ell'$ is visible at $\ell$, so it lies in the frame of $\ell$ or in an enclosing one; the conditions, the objects in scope and the background at $\ell'$ are then among those at $\ell$, that is, $B(W_{\ell'})\subseteq B(W_\ell)$. By induction $p_{\ell'}$ follows from $B(W_{\ell'})$ and its sources, hence from $B(W_\ell)$ and its sources, and $p_\ell$ follows from $B(W_\ell)$ and the $p_{\ell'}$.

\paragraph{Proposition~\ref{prop:answer} (The answer is derived, not solved).} The relation $\models^{\circ}$ is entailment in the signature in which \kw{asked} is a set constant with no defining axiom. A valid obligation $B(W),A\models^{\circ}\kw{asked}\subseteq S$ therefore holds under every interpretation of \kw{asked} that satisfies $B(W),A$: the inclusion follows from what the cited entries say of the set, and from nothing the definition says. For the second part, consider a goal $\kw{ask}\ x:T\ \kw{where}\ D\ \kw{with}\ P$ whose definition mentions no object of the problem, as in ``find all $n$ such that $P(n)$'', and let $S$ be the correct answer, $\Sigma\models\kw{asked}=S$. The equation is then a closed statement of the library, and it follows from the definition $\kw{asked}=\{x\mid D\,x\wedge P\,x\}$ alone. With the definition among the premises of support, both support obligations of $\kw{answer}\ S$ would be valid for every basis, the empty one included, in every program for the problem.

\paragraph{Proposition~\ref{prop:categorical} (Withdrawal on categorical knowledge).} Let $v$ be the one valuation of $\Sigma,C(W)$, in a world reached by a decided run and without chosen objects, as the programs of word problems are. By Corollary~\ref{cor:consistency} and its proof $v\models V(W)$, and every valuation of $V(W)$ is one of $\Sigma,C(W)$, so $v$ is the one valuation of $V(W)$ as well. Hence for $p$ over the quantities of $\Sigma$: $V(W)\not\models p$ iff $v\not\models p$ iff $v\models\neg p$ iff $\Sigma,C(W)\models\neg p$. A truth obligation $V(W)\models p$ is valid when $v\models p$ and has the countermodel $v$ otherwise, and which holds is found by evaluating $p$ at $v$.

\paragraph{Proposition~\ref{prop:library} (Library independence).} No rule of Figure~\ref{fig:core-rules} examines a proposition except to place it in a frame or in a premise list, and Lemma~\ref{lem:invariant} uses of $\Sigma$ only that $\mathcal B\subseteq\Sigma$; so the results hold for the knowledge that any library contributes. Let $\Sigma=\Sigma_0,\mathcal A$ and suppose the proofs of the certificate use, of $\mathcal A$, only the instances $\mathcal A'$. Each obligation $\Gamma\models p$ of the run is then valid with $\Gamma$ replaced by $\Gamma$ without $\mathcal A\setminus\mathcal A'$, and a countermodel of an obligation remains one when premises are removed. The run is therefore a decided run for the knowledge $\Sigma_0,\mathcal A'$, with the same worlds apart from the knowledge, and the results apply to it. Finally, let a theorem $\forall o:K.\ p$ of the library have a truth certificate. By Corollary~\ref{cor:truth}, applied to the program that checking the library builds from it, $p$ follows from the definitions of $K$, so each instance of the theorem is entailed by the instances of those definitions at the same object. When a definition is hidden from programs, the knowledge of a program contains the theorem's instance and not the definition's; it is then weaker than the knowledge with the definition, and every obligation valid in it remains valid when the definition is added. In both cases a verdict that uses the instance depends on the meaning the library gives the quantity and on no assumption.

\section{Checking: Details}
\label{app:checking}

\begin{table}[h]
\caption{The checkers on which verdicts rest. Lines of Rust, comments and blank lines excluded.}
\label{tab:tcb}
\small
\begin{tabular}{@{}llr@{}}
\toprule
checker & accepts & lines \\
\midrule
linear arithmetic & Farkas certificates over $\mathbb Q$ & 468 \\
propositional & resolution certificates & 217 \\
equality & congruence certificates & 344 \\
combined theories & certificates of the SMT procedure, which calls the three above & 1{,}124 \\
kernel & proof terms and evaluations in the logic of Lean~4 & 12{,}834 \\
\bottomrule
\end{tabular}
\end{table}

Table~\ref{tab:tcb} lists the checkers. They are small because each accepts one narrow form of evidence; the simplex, the SAT and SMT procedures, the enumeration, the retrieval of lemmas and the language models are not in the list and can be wrong without a wrong verdict resulting.

\paragraph{The audit by Lean.}\label{sec:audit}

Small checkers are still code we wrote. For the word problems we therefore check the verdicts a second time by a path that shares nothing with the first except the obligations themselves.

Each verdict is restated as a theorem of Lean~4 with Mathlib. A proved obligation $\Gamma\models p$ becomes a theorem with the premises as hypotheses and $p$ as its statement; a refuted one becomes the statement that, at the values of the countermodel, every premise holds and $p$ does not. Lean then proves each theorem with its own tactics, a hypothesis by name, linear arithmetic, a general-purpose procedure, and numeral normalization for the countermodels, and its kernel checks the result. Our certificates are not read. A theorem counts only if it enters Lean's environment without error and its proof uses neither \texttt{sorry} nor an axiom that trusts the compiler.

Every verdict passes: 43{,}379 proofs and 1{,}088 refutations of truth obligations, and 2{,}527 proofs and 1{,}139 refutations of support obligations, 30{,}000 distinct theorems after identical statements are merged, in 105 seconds on 32 cores. Our own run decides the same obligations, search included, in eleven seconds on eight cores; the comparison is not like for like, since Lean searches for each proof and our checkers only check.

The audit also runs a negative control, which is how the consistency of the reasoning worlds was established empirically (\S\ref{sec:metatheory}). Each proved obligation is restated with its goal negated; such a theorem is provable exactly when the premises are contradictory. None of the 28{,}224 is.

Three things the audit does not cover, and we do not claim. It checks the verdict on each obligation, not that the elaborator produced the right obligations; the selection of premises is reproduced from our implementation and not derived independently. It was run for the word problems only: an audit of the olympiad run would have to re-prove obligations that our own search, with a kernel behind it, mostly could not prove. And it found one imprecision of ours: the text of a proposition that contains no variable, such as $1/4\neq0$, does not determine whether its numerals are rationals or naturals, and Lean read five such texts as statements about naturals. The obligations were decided and audited as statements about rationals, as the programs mean them; the elaborator should write the type.

\paragraph{Cost.} Elaborating the 302 word-problem programs takes 0.6 seconds and deciding their 44{,}472 obligations eleven seconds on eight cores. Checking is cheap for reasons of design: no search runs on the trusted path; a Farkas certificate is a few numbers where a general proof term is a long derivation; the mathematical library is loaded once; and every obligation has an explicit, small premise list, so obligations are decided independently and in parallel. On the full Mathlib export the kernel runs in 1{,}012 seconds on one thread against 2{,}179 for Lean's own checker on the same file.

\end{document}